# Electrically switchable periodic-chaotic attractor in semiconductor lasers

Yang Chen[1,2], Yuanlong Fan[3], Yunzhi Zhu[1,2], Zhe Wang[4], Jun-Yong Yan[4], Mingjin Wang[1], Yongtao Wu[1,2], Guangliang Sun[1,2], K. Alan Shore[5], Zhiwei Guo[6,*], Cheng-Wei Qiu[4,†] & Wanhua Zheng[1,2,‡]

[1]Laboratory of Solid State Optoelectronics Information Technology, Institute of Semiconductors, Chinese Academy of Sciences, Beijing 100083, China

[2]Center of Materials Science and Optoelectronics Engineering, University of Chinese Academy of Sciences, Beijing 100049, China

[3]Hangzhou Institute of Technology, Xidian University, Hangzhou, 311200, China

[4]Department of Electrical and Computer Engineering, National University of Singapore, Singapore, Singapore

[5]School of Computer Science and Electronic Engineering, Bangor University, Bangor, LL57 1UT, United Kingdom

[6]Key Laboratory of Advanced Micro-Structured Materials, School of Physics Science and Engineering, Tongji University, Shanghai 200092, China

e-mail: [*] 2014guozhiwei@tongji.edu.cn; [†] chengwei.qiu@nus.edu.sg; [‡] whzheng@semi.ac.cn

## Abstract

**Semiconductor lasers have achieved control over optical mode characteristics through non-Hermitian physics. However, nonlinear coupling between the carriers and the optical field gives rise to distinct attractors that govern the long-term behaviour of the laser. How these attractors relate to non-Hermitian mode evolution remains largely elusive. Here we demonstrate electrical switching between periodic and chaotic attractors in dual-ridge laser diodes. An attractor-associated effective-Hamiltonian framework identifies a finite dynamic phase transition region under independent current control of the two ridges, linking non-Hermitian mode reorganization to carrier-field dynamics. Within this region, enhanced nonlinear carrier-field interactions drive complex evolution between periodic and chaotic attractors. Time-resolved intensity measurements experimentally confirm these attractors, while the relative phase and amplitude ratio between the two ridge fields reveal the accompanying non-Hermitian mode reorganization. The chaotic optical output exceeds 35 mW, notably higher than that of other chaotic lasers without external feedback or amplification. A travelling-wave model reproduces the observed linewidth broadening across the longitudinal-mode comb and attributes it to shared carrier dynamics. These results extend non-Hermitian laser control from optical mode selection to the electrical selection of dynamical states.**

# Introduction

Non-Hermitian photonics has provided a compact spectral language for open optical systems. Within this framework, exceptional points (EPs), at which eigenvalues and eigenvectors coalesce, organize symmetry breaking, mode selection, chiral response and enhanced perturbative sensitivity [1-9]. In active photonic structures, non-Hermitian engineering has enabled pump-induced transitions, PT-symmetric lasing, single-mode selection and directional emission [10-21]. These phenomena are commonly characterized through the eigenspectrum of a coupled-mode Hamiltonian with specified gain, loss, detuning and coupling [2,4]. In active nonlinear systems, however, the optical parameters can evolve with the system state, allowing sustained dynamics that extend beyond stationary eigenmodes [22,23]. Even when nonlinear or time-dependent Hamiltonians are considered, their optical eigenspectra alone do not determine the active system’s attractors, the long-time stationary, periodic, quasiperiodic or chaotic states into which it settles [24,25]. Connecting non-Hermitian spectral evolution with nonlinear attractor dynamics therefore offers a broader perspective on the control of active photonic systems.

In semiconductor lasers, this interplay arises naturally from the coupling between the optical fields and carrier reservoirs. The optical field depletes the carriers through stimulated emission, while the resulting carrier redistribution modifies the gain and refractive index that govern the field itself [24,26,27]. Consequently, the optical Hamiltonian can evolve in time with the carrier–field state even under constant electrical injection [23,24,26]. Sustained carrier-field oscillations accompany non-Hermitian optical mode reorganization across a finite pump interval referred to as the dynamic phase transition region (DPTR) [25,28]. Within this region, lateral optical coupling not only determines the supermode splitting but also drives nonlinear carrier–field interactions. Coherent lateral coupling can modulate photon density and drive carrier feedback through differential gain and carrier-induced frequency modulation [27,29-34]. Under electrical control, this internal feedback gives access to periodic, quasiperiodic and chaotic states without an external cavity or optical injection. Beyond identifying this region, a fundamental question is how this non-Hermitian mode reorganization relates to the accessible nonlinear states and their selection by the two injection currents.

Chaotic semiconductor lasers have been widely explored for physical random-bit generation, secure communication, nonlinear photonic processing and chaos synchronization, while integrated chaotic microcombs have enabled wavelength-parallel random-bit generation, optical decision making and interference-resilient ranging [29,35-42]. However, most established semiconductor-laser chaos schemes rely on external optical feedback, optical injection or integrated delay lines [31-33,35,43], although free-running routes include polarization, dual-mode microlasers and multimode quantum cascade laser chaos [29,44-47]. To the best of our knowledge, the device reported here achieves the highest reported direct optical output power of approximately 35 mW among free-running semiconductor lasers operating in the chaotic regime, without external optical feedback, injection or amplification.

Here we show that the two independent injection currents electrically switch the accessible carrier–field attractors of a laterally coupled semiconductor laser within the DPTR. We combine the attractor-associated effective Hamiltonian with nonlinear dynamical analysis to connect non-Hermitian mode evolution with the carrier–field attractors. The resulting model maps the reorganization of the attractor landscape across the two-dimensional pump space. Experiments reveal electrically programmable periodic and chaotic dynamics supported by time-resolved intensity measurements and nonlinear time-series analysis [48-50]. Near- and far-field measurements further resolve the accompanying spatial mode reorganization across the DPTR. A travelling-wave model (TWM) [51,52] includes longitudinal propagation, multiple longitudinal modes and spatial carrier dynamics, and reveals the collective response of the longitudinal modes to carrier modulation. Finally, we illustrate the laser as a reconfigurable source for stochastic computing [53]. These results extend non-Hermitian laser design from selecting stationary eigenmodes to electrically programming nonlinear dynamics, opening a compact route to real-time, reconfigurable photonic computing on a chip [39,54-56].

# Results

## Non-Hermitian mode reorganization

The experiments and theory described here focus on two laterally coupled ridge lasers with independent electrical contacts, as shown in Fig. 1a. Scanning electron micrographs of the fabricated device resolve the two parallel ridges and the gap between them (Fig. 1d). Each ridge supports a complex optical field and a carrier reservoir. The two injection currents tune the ridge gain and detuning and select distinct carrier–field attractors. The schematics in Fig. 1a represent low-dimensional projections of qualitatively distinct carrier–field attractors, while the arrows indicate temporal evolution of their trajectories, ranging from compact periodic or quasiperiodic motion to an extended chaotic state. This viewpoint parallels the established description of semiconductor laser’s external feedback dynamics, in which destabilization of the relaxation oscillation reorganizes low-dimensional attractors on the route to chaos [31,43]. Here, however, the feedback is generated internally by inter-ridge coupling and carrier-mediated feedback, without an external cavity or delay line. We capture this active system using a reduced ordinary differential equation (ODE) model containing two carrier densities, $N_1$ and $N_2$, and two complex optical fields, $E_1$ and $E_2$ [24,28]:

$$\frac{dN_{1,2}}{dt} = P_{1,2} - R(N_j) - v_g g_{1,2}(N_j)\chi \left|\boldsymbol{E}_{1,2}\right|^2 \tag{1}$$

$$\frac{d\left|\boldsymbol{E}_{1,2}\right|}{dt} = v_g G_{1,2}\left|\boldsymbol{E}_{1,2}\right| \mp v_g \left|\boldsymbol{E}_{2,1}\right| \kappa \sin\Delta\phi \tag{2}$$

$$\frac{d\Delta\varphi}{dt} = \alpha v_g (G_1 - G_2) + \kappa (\frac{\left|\boldsymbol{E}_1\right|}{\left|\boldsymbol{E}_2\right|} - \frac{\left|\boldsymbol{E}_2\right|}{\left|\boldsymbol{E}_1\right|}) v_g \cos\Delta\varphi - \Delta\omega \tag{3}$$

Here $P_j$, $\varphi_j$ and $\delta\omega_j$ denote the carrier injection rate density, optical phase and current-induced frequency detuning of ridge $j$, respectively. We define $\Delta\varphi = \varphi_2 - \varphi_1$, $\Delta\omega = \delta\omega_2 - \delta\omega_1$ and photon density $S_j = \chi|E_j|^2$, with $\chi = \varepsilon_0 n_{\mathrm{g}} n_{\mathrm{m}}/(2\hbar\omega_0)$. $\alpha$ is the linewidth enhancement factor and $\kappa$ is the lateral coupling coefficient. Carrier recombination is $R(N_j) = AN_j + BN_j^2 + CN_j^3$, where $A$, $B$ and $C$ are the monomolecular, bimolecular and Auger coefficients. The logarithmic material gain is $g_j(N_j) = g_0 \ln(N_j/N_{\mathrm{tr}})$, where $g_0$ is the gain coefficient and $N_{\mathrm{tr}}$ is the transparency carrier density. To connect the carrier–field dynamics described by equations (1)–(3) with a spectral representation, we define the instantaneous active Hamiltonian,

$$\boldsymbol{H}(t) = v_g \begin{bmatrix} iG_1(t) + \gamma_1(t) & \kappa \\ \kappa & iG_2(t) + \gamma_2(t) \end{bmatrix} \tag{4}$$

Here the diagonal terms are $G_j = [\Gamma g_j(N_j) - \alpha_{\mathrm{i}} - \alpha_{\mathrm{m}}]/2$ and $\gamma_j = \alpha\Gamma g_j(N_j)/2 + \delta\omega_j/v_{\mathrm{g}}$, where $\alpha_{\mathrm{i}}$ and $\alpha_{\mathrm{m}}$ are the internal and mirror losses, respectively. Thus, the linewidth-enhancement factor couples carrier-induced changes to the phase evolution [27,30]. The net current-induced change in the effective refractive index of each ridge red-shifts its Fabry–Perot longitudinal modes. The corresponding frequency detunings are $\delta\omega_i = A_f I_i^2 + B_f I_i$, where $I_j$ is the injection current of ridge $j$. The coefficients $A_f$ and $B_f$ are obtained from the measured current-induced longitudinal-mode shifts after applying the thermal-crosstalk correction as derived in Supplementary Note 1.

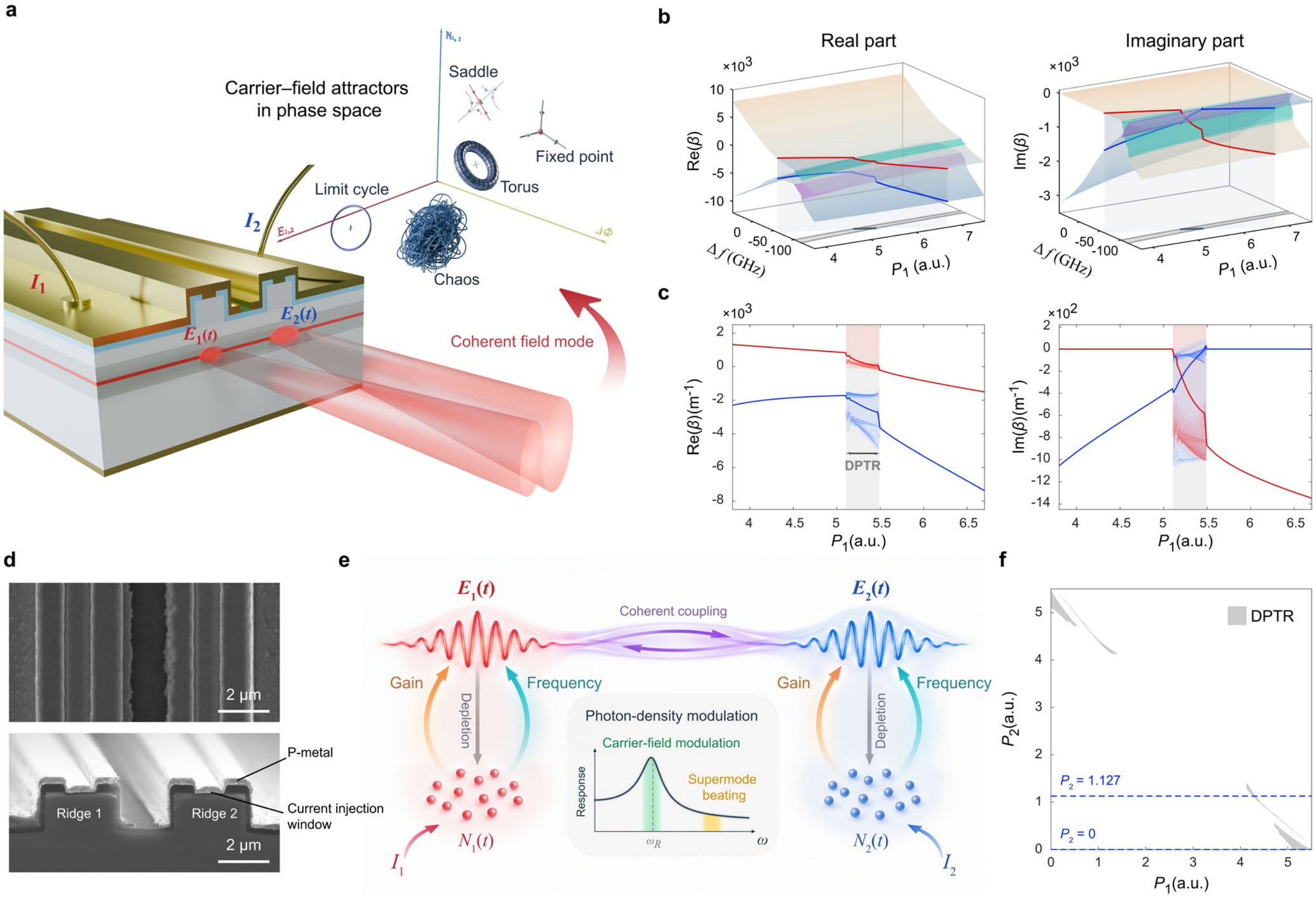

**Fig. 1 | Identification and physical origin of the dynamic phase transition region (DPTR). a,** Schematic of the independently biased coupled-ridge device and projections of the carrier–field attractors in phase space. **b,** Real and imaginary eigenvalue surfaces of the attractor-associated effective Hamiltonian in the bare frequency detuning $\Delta f$-$P_1$ parameter space, with $\alpha = 4$ and $P_2 = 0$. The cyan and violet regions on the two eigenvalue surfaces indicate the DPTR, while the curves mark the measurement-based single-element pump path. **c,** Calculated real and imaginary spectral evolution along the measurement-based single-element pump path in b. The curves give the eigenvalues of the attractor-associated effective Hamiltonian. Within this region, the coloured distributions give the time-weighted occupancy density of the instantaneous eigenvalues along the attractor. **d,** Scanning electron micrographs of the fabricated device from above (top) and at the end facet (bottom). **e,** Carrier–field feedback mechanism. Perturbations of the inter-ridge photon-density transfer excite a carrier–photon response enhanced near the relaxation-oscillation band, with feedback through gain and carrier-induced frequency modulation. The frequency-selective response curve is schematic. **f,** Calculated map of the DPTR in the two-dimensional ($P_1$, $P_2$) pump plane. Dashed lines mark the single-element ($P_2 = 0$) and dual-element ($P_2 = 1.127$) pumping paths, respectively.

The corresponding instantaneous propagation eigenvalues of $\boldsymbol{H}(\mathrm{t})/v_{\mathrm{g}}$ are

$$\beta_{\pm} = iG_{\mathrm{sam}} + \gamma_{\mathrm{sam}} \pm \sqrt{\kappa^2 + (iG_{\mathrm{diff}} + \gamma_{\mathrm{diff}})^2} \tag{5}$$

Here $G_{\mathrm{sam}}$ and $G_{\mathrm{diff}}$ denote the mean and half-difference of $G_1$ and $G_2$, respectively, while $\gamma_{\mathrm{sam}}$ and $\gamma_{\mathrm{diff}}$ denote the corresponding mean and half-difference of $\gamma_1$ and $\gamma_2$. The mean terms set the common amplification and propagation-constant origin, whereas the differential terms form the complex contrast entering the square-root splitting. The corresponding supermode frequency splitting is $\Delta f_{\mathrm{SM}} = v_{\mathrm{g}}\, \mathrm{Re}(\beta_{+} - \beta_{-})/(2\pi)$. Equation (5) gives the instantaneous eigenvalues when the carrier-dependent coefficients are evaluated along the dynamical trajectory. For a nonstationary state, $\boldsymbol{H}(t)$ evolves along the carrier–field trajectory that samples the attractor. We therefore construct an attractor-associated effective Hamiltonian by time-averaging the carrier-dependent optical parameters along the long-time trajectory. The relation between instantaneous $\boldsymbol{H}(t)$, the attractor-associated Hamiltonian and the carrier-dressed linear response is detailed in Supplementary Note 2.

Figure 1b presents the real and imaginary optical eigenvalue surfaces of the attractor-associated effective Hamiltonian as a function of bare frequency detuning $\Delta f$ and normalized pump $P_1$, with $\alpha = 4$ and $P_2 = 0$. The bare frequency detuning is introduced as an independently prescribed parameter of the active model. For each value of the pump, the attractor-associated effective Hamiltonian is constructed by averaging the carrier-dependent optical parameters along the long-time attractor of the joint carrier–field state ($N_1$, $N_2$, $E_1$, $E_2$). Its eigenvalues form the displayed surfaces. The cyan and violet bands mark the two eigenvalue branches over the finite DPTR. For $\alpha = 0$, Supplementary Fig. S4 likewise shows this region at nonzero detuning, while the EP remains a point-like eigenvalue coalescence at zero detuning. Thus, the DPTR is a finite dynamical pump interval, not an enlarged spectral degeneracy. In the device, however, detuning varies with pumping according to the measured current-induced mode shifts (see Supplementary Note 1). The curves trace this measurement-based pump relation for single-element pumping. Following this path, Fig. 1c gives the calculated real and imaginary eigenvalue evolution with $P_2 = 0$. The curves represent the eigenvalues of the attractor-associated effective Hamiltonian, while the coloured distribution within the DPTR records the time-weighted occupation of the instantaneous eigenvalues along the carrier–field trajectory.

Together, the instantaneous and attractor-associated spectra describe how the optical eigenvalues reorganize across the DPTR, but they do not resolve the carrier-mediated feedback that underlies this dynamical reorganization. To examine this feedback locally, we linearize equations (1)–(3) about a stationary state $\boldsymbol{X}_{\mathbf{0}}$ by small-signal analysis, obtaining $\dot{\boldsymbol{u}} = \boldsymbol{A}_{\mathbf{E}}\boldsymbol{u} + \boldsymbol{B}_{\mathbf{N}}\boldsymbol{n}$ and $\dot{\boldsymbol{n}} = \boldsymbol{B}_{\mathbf{E}}\boldsymbol{u} + \boldsymbol{A}_{\mathbf{N}}\boldsymbol{n}$, where $\boldsymbol{u}$ and $\boldsymbol{n}$ are the complex-field and carrier perturbation vectors. For each normal mode, the field and carrier perturbations share the common time dependence $\mathrm{e}^{st}$; a general small perturbation is a superposition of these modes. Eliminating $\boldsymbol{n}$ gives the Schur complement in equation (6a), with self-energy $\mathbf{\Sigma}_{\mathbf{N}}(s) = \boldsymbol{B}_{\mathbf{N}}(s\boldsymbol{I}_{\mathbf{2}} - \boldsymbol{A}_{\mathbf{N}})^{-1}\boldsymbol{B}_{\mathbf{E}}$. Here $\boldsymbol{A}_{\mathbf{E}}$ and $\boldsymbol{A}_{\mathbf{N}}$ are the field and carrier Jacobian blocks, $\boldsymbol{B}_{\mathbf{E}}$ and $\boldsymbol{B}_{\mathbf{N}}$ are the cross-coupling blocks, and $s$ is the complex growth rate. The self-energy is retarded and frequency dependent, representing the feedback pathway in which field fluctuations modulate stimulated carrier depletion and the resulting carrier perturbations return to the optical field through differential gain and linewidth enhancement factor mediated phase and frequency modulation. This self-energy term enters the characteristic equation that determines the complex eigenvalues of the linearized carrier–field dynamics (Supplementary Note 2). The roots of equation (6a) therefore determine the local linear stability of the stationary carrier–field state.

$$\det[sI_4 - A_E - \Sigma_N(s)] = 0 \tag{6a}$$

$$f_{\mathrm{P},1} = -f_{\mathrm{P},2} = -2\kappa v_{\mathrm{g}}\sqrt{S_1 S_2}\,\sin\Delta\varphi \tag{6b}$$

$$N_{1,j} = -\frac{v_{\mathrm{g}} g_j}{\omega_{\mathrm{R},j}^2 - \omega^2 + \mathrm{i}\omega\gamma_{\mathrm{R},j}} f_{\mathrm{P},j,\omega} \tag{6c}$$

Figure 1e schematically illustrates the carrier–photon feedback mechanism in the coupled laser system. To clarify why this feedback is frequency selective, equation (6b) shows how the relative optical phase and the local photon densities determine the inter-ridge photon transfer rate $f_{\mathrm{P},j}$. Coherent lateral coupling redistributes photons between the ridges without changing their total density, thereby modulating stimulated carrier depletion in each ridge. The small-signal response of the local carrier–photon subsystem [30,31] depends on the frequency of this exchange. For a harmonic component $f_{\mathrm{P},j,\omega}$ of the photon transfer rate at angular frequency $\omega$, equation (6c) gives the complex amplitude $N_{1,j}$ of the carrier-density oscillation. Here $\omega_{\mathrm{R},j}$ and $\gamma_{\mathrm{R},j}$ denote the angular frequency and damping rate of the local relaxation oscillations, respectively. The inset in Fig. 1e illustrates the resulting frequency dependence. The ordinary supermode beat frequency lies well above the relaxation-oscillation band, where the carrier response is weak. Beating at this frequency alone therefore provides insufficient carrier feedback to account for the dynamics within the DPTR. However, components of the coupling-induced modulation near relaxation-oscillation frequency $\omega_{\mathrm{R},j}$ are preferentially enhanced in the carrier response. This frequency-selective carrier response contributes to the reorganization of the carrier–field attractor within this region.

## Electrical control reorganizes the carrier–field attractors

We next use nonlinear-dynamical analysis to resolve how the carrier–field attractors reorganize along the two dashed pumping paths through the DPTR in Fig. 1f, corresponding to single-element ($P_2 = 0$) and dual-element ($P_2 = 1.127$) pumping. Figure 2a records the local maxima of the coherent total-field intensity $|E_1 + E_2|^2$. The corresponding dynamics exhibit distinct bifurcation structures along the two pump paths. Along the single-element pumping path, an extended branch of stable period-one pulse orbits is flanked by two narrow multibranched bands near the lower and upper DPTR boundaries. Stationary emission is recovered outside this region. This bifurcation diagram provides the dynamical context for the spectral reorganization under single-element pumping in Fig. 1c. Under dual-element pumping, the regular response develops into a quasiperiodic band and subsequently broadens into a densely occupied chaotic band, with narrow regular windows embedded in the transition. This evolution is consistent with the quasiperiodic route to chaos established for feedback-driven semiconductor lasers [31-33,43], although here the feedback is generated internally by the coupled carrier–field dynamics.

Under single-element pumping, the attractor at $(P_1, P_2) = (5.411, 0)$ supports a stable period-one pulse orbit (Fig. 2b, left). The carrier–field trajectory closes onto a compact loop, and the projected Poincaré section contains a single return. The RF spectrum is dominated by a 3.94 GHz component and its harmonics, close to the relaxation-oscillation frequency. At $(P_1, P_2) = (5.486, 0)$, the output exhibits rhythmically organized chaotic pulsations (Fig. 2b, right). The pulse sequence retains a pronounced recurrence pattern, while the pulse widths, peak amplitudes and intervals vary from cycle to cycle. Prominent RF components near 2.60 and 3.33 GHz accompany a broadened, loop-like attractor and branched Poincaré returns. The maximal Lyapunov exponent is approximately 0.95 $\mathrm{ns}^{-1}$.

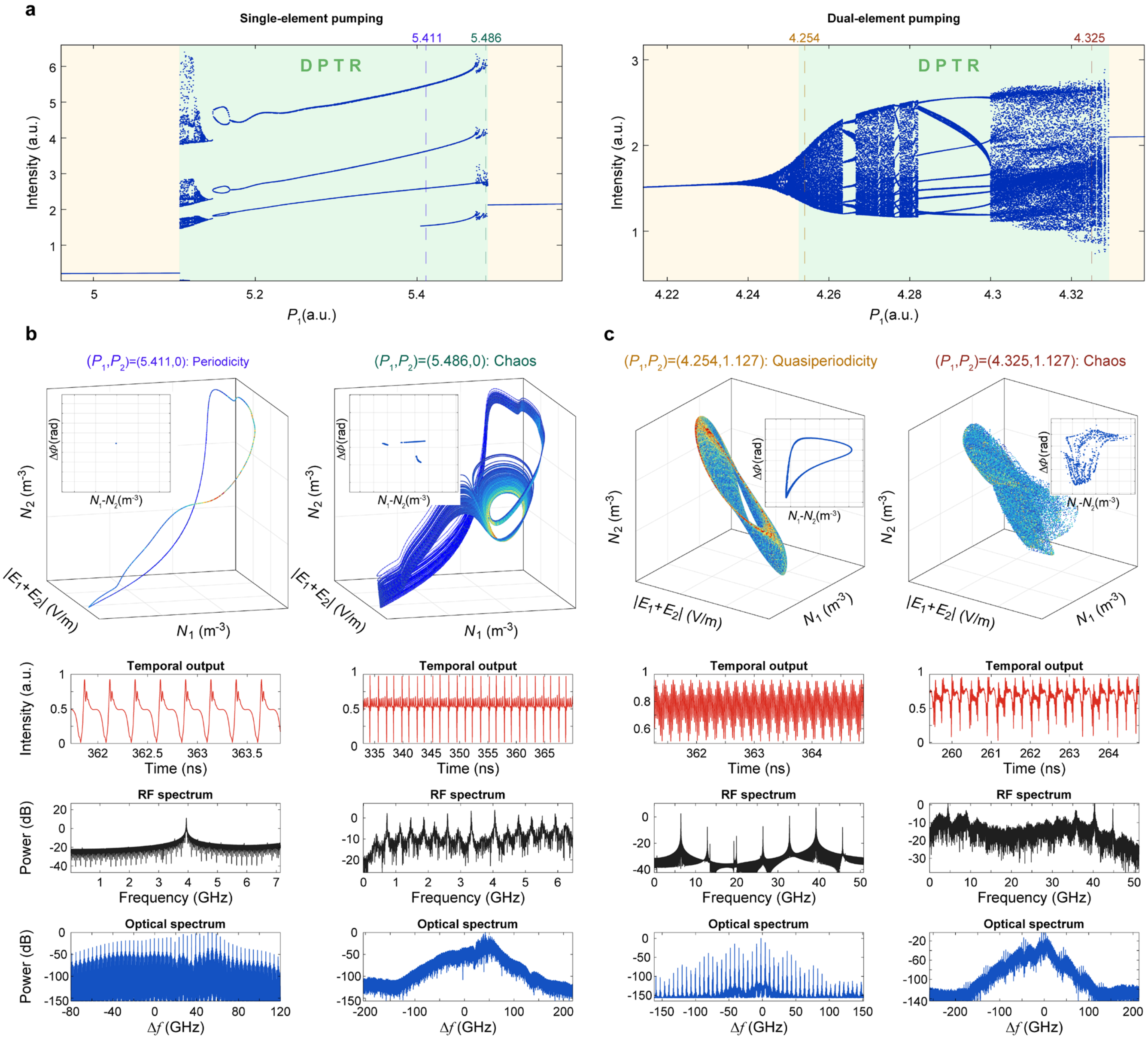

Fig. 2 | **Electrically controlled bifurcations and carrier–field attractor reorganization. a,** Bifurcation diagrams versus normalized pump $P_1$ for single-element pumping with $P_2 = 0$ (left) and dual-element pumping at $P_2 = 1.127$ (right). The green shading indicates the DPTR, and the coloured dashed lines locate the states shown below. **b,** Single-element pumping states at $(P_1,P_2) = (5.411,0)$ (left) and $(5.486,0)$ (right), showing a three-dimensional projection of the carrier–field attractor with the projected Poincaré section inset, followed by the temporal output, RF spectrum and optical spectrum. **c,** Dual-element pumping states at $(P_1,P_2) = (4.254,1.127)$ (left) and $(4.325,1.127)$ (right).

Dual-element pumping accesses a different region of the attractor landscape. At $(P_1,P_2) = (4.254,1.127)$, the attractor is quasiperiodic: the carrier–field trajectory evolves on a torus, the Poincaré section forms a closed curve, and the RF spectrum contains two incommensurate components near 6.44 and 39.26 GHz together with their combination lines (Fig. 2c, left). At $(P_1,P_2) = (4.325,1.127)$, the torus has broken into a broadened, banded attractor. The Poincaré section no longer forms a closed curve but occupies a finite area while retaining remnants of the toroidal skeleton (Fig. 2c, right). Its maximal Lyapunov exponent is 5.83 $ns^{-1}$.

## Experiments verify electrically selected nonlinear states

The contrast between single- and dual-element pumping is also evident in the measured intensity dynamics. Details of the optical measurement configurations, instrumentation and data-acquisition procedures are provided in Methods. Figure 3a displays each measured temporal intensity signal $A(t)$ and its corresponding three-dimensional delay-coordinate phase portraits of the reconstructed attractors, $[A(t), A(t + \tau), A(t + 2\tau)]$. For single-element pumping at $I_2 = 0$, the closed portraits and repeating temporal waveforms at $I_1 = 186$ and 188 mA identify periodic oscillations corresponding to the period-one state at $(P_1,P_2) = (5.411,0)$ in Fig. 2b. At $I_1 = 196$ mA, recurrent pulse patterns develop with varying widths, peak amplitudes and spacings. The reconstructed trajectory retains a folded, loop-like skeleton, paralleling the pulse organization of the calculated state at $(P_1,P_2) = (5.486,0)$ in Fig. 2b. Under dual-element pumping at $I_2 = 30$ mA, the phase portraits exhibit two distinct geometrical organizations. At $I_1 = 160$, 162 and 166 mA, the trajectories retain a tent-like folded structure surrounding a central void. The $I_1 = 160$ mA trajectory is concentrated on a period-one closed curve and produces a repeating pulse train. At 162 and 166 mA, the reconstructed phase portraits broaden and fold. At $I_1 = 172$, 178 and 190 mA, the reconstructed trajectories reorganize into extended, spindle-like structures. Their outlines and internal folding vary with current. Across the $I_1$ = 162-190 mA chaotic state range at $I_2 = 30$ mA, the direct optical output remains above 35 mW without external optical feedback or amplification (Supplementary Note 1 and Fig. S3). This power provides a practical margin for optical splitting and photodetection without post-amplification. By adjusting the two injection currents, we select different dynamical states with distinct attractor structures, consistent with the predictions in Fig. 2.

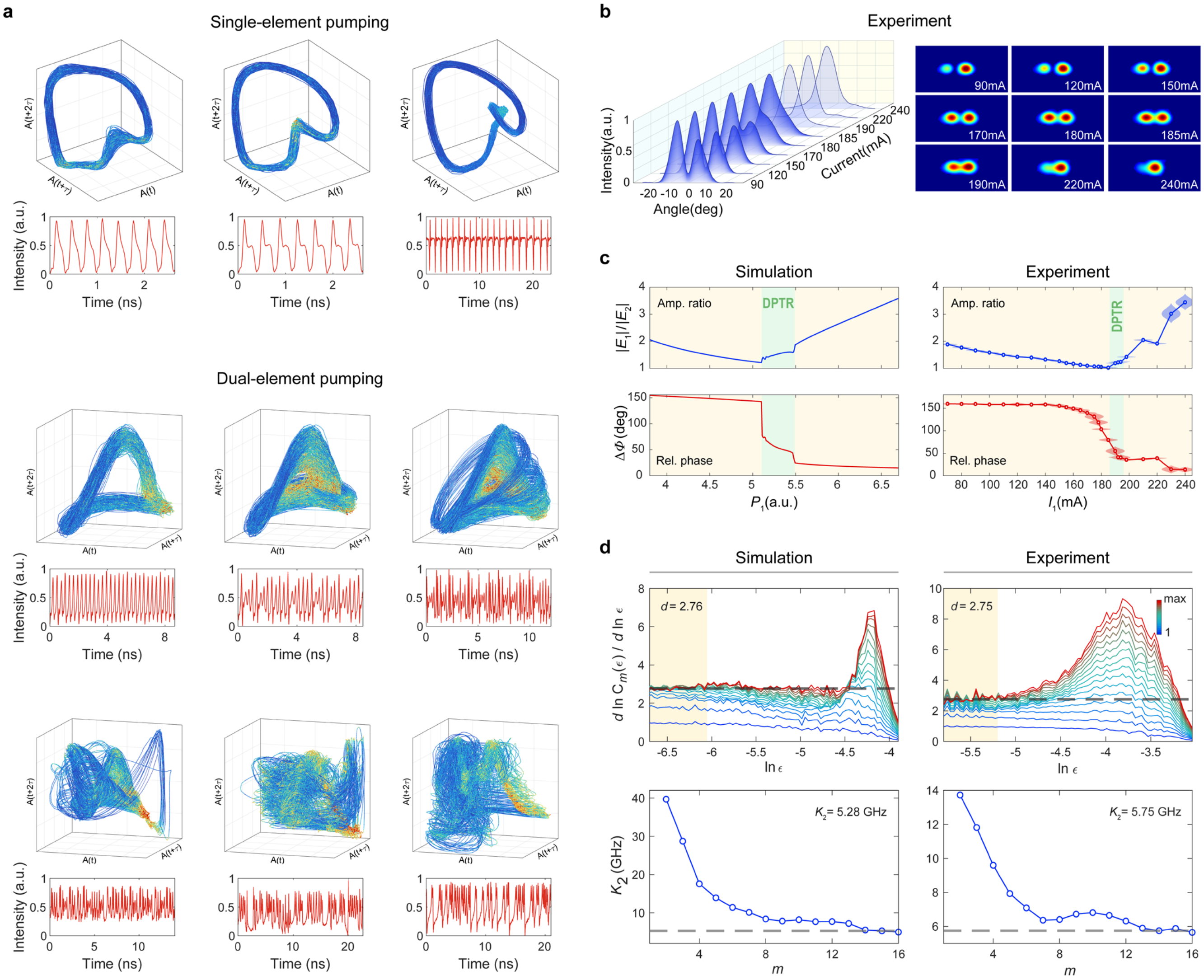

**Fig. 3 | Experimental identification of nonlinear dynamical states. a,** Three-dimensional delay-coordinate phase portraits of reconstructed attractors and the corresponding temporal traces. For single-element pumping, $I_2 = 0$ and $I_1 = 186$, 188 and 196 mA (upper row, left to right). For dual-element pumping, $I_2 = 30$ mA and $I_1 = 160$, 162, 166, 172, 178 and 190 mA (middle and lower rows, left to right). **b,** Measured far-field angular distributions (left) and representative near-field images (right) during a single-element current sweep with $I_2 = 0$ and $I_1$ varied. **c,** Simulated (left) and experimental (right) amplitude ratio and relative phase, plotted against $P_1$ and $I_1$, respectively. **d,** Local slopes of the correlation sum versus logarithmic distance for increasing embedding dimension $m$ (top), and $K_2$-entropy versus $m$ (bottom). The shaded intervals and dashed lines identify the scaling intervals and plateau estimates, respectively. The experimental trace at $(I_1, I_2) = (178, 30)$ mA ($D = 2.75$, $K_2 = 5.75$ GHz) is compared with the simulated result at $(P_1, P_2) = (4.325, 1.127)$ ($D = 2.76$, $K_2 = 5.28$ GHz).

These temporal dynamics accompany a change in the spatial organization of the coupled field. Figure 3b shows the measured far-field angular distributions and representative near-field images as $I_1$ is varied with $I_2 = 0$. The amplitude ratio and relative phase are obtained by jointly fitting the near- and far-field data, which provide complementary constraints on the two-ridge field. Figure 3c compares the resulting amplitude ratio and relative phase from simulation (left) and experiment (right). Across the transition, the coupled field undergoes a rapid transition from the out-of-phase mode to the in-phase mode, accompanied by a pronounced redistribution of optical intensity between the two ridges. This spatial evolution provides an experimental counterpart to the spectral transition in Fig. 1c.

To quantify the geometric complexity and dynamical unpredictability of the reconstructed dynamics, we evaluated the correlation dimension $D$ and $K_2$-entropy (the definitions and convergence criteria are detailed in Methods) in Fig. 3d, which characterize the effective dimensionality of the attractor and the rate of information loss, respectively [48,49]. For the trace under single-element pumping, the strongly pulsed waveform introduces competing temporal scales that prevent robust convergence of these invariants. We therefore focus on the state under dual-element pumping at $(I_1, I_2) = (178,30)$ mA, for which $D$ saturates at 2.75 with increasing embedding dimension and $K_2$-entropy converges to a finite positive plateau of 5.75 GHz, supporting the identification of low-dimensional deterministic chaos. To match the experimental oscilloscope bandwidth, the simulated coherent output intensity was passed through a 12.5 GHz low-pass response before the same nonlinear time-series analysis. The corresponding simulated state yields $D = 2.76$ and $K_2 = 5.28$ GHz. Additional estimates of $D$ and $K_2$-entropy at other dual-element experimental bias points are presented in Supplementary Note 3 and Supplementary Fig. S6.

## Collective dynamics of longitudinal-mode comb

The reduced ODE retains one complex envelope per laterally coupled element and eliminates the longitudinal coordinate, whereas the device supports multiple Fabry–Perot longitudinal modes. We therefore use a travelling-wave model (TWM) to determine whether the carrier-mediated dynamics within this region persist when polarization relaxation, electrothermally induced gain-peak redshift, spatial hole burning and carrier diffusion are included [51,52]. Its field equations are

$$\left(\pm\partial_z + v_g^{-1}\partial_t\right)E_j^{\pm} = -\frac{\alpha_i E_j^{\pm}}{2} + \frac{\Gamma P_j^{\pm}}{2} - \frac{i\alpha\Gamma g_{j,\mathrm{LEF}}^{\pm}E_j^{\pm}}{2} + i\kappa E_k^{\pm} - i\left(\frac{\delta\omega_{cj}}{v_g}\right)E_j^{\pm} \tag{7}$$

Here $E_j^{\pm}$ and $P_j^{\pm}$ are the forward and backward fields and their polarization responses, respectively. The model includes three additional dynamical components: $P_j^{\pm}$ obey first-order polarization relaxation equations driven by the local gain-weighted fields; the mean carrier density $N_{0j}$ evolves through injection, recombination, stimulated depletion and longitudinal diffusion; and the carrier grating $N_{\mathrm{g}j}$ evolves through differential recombination, counter-propagating-wave interference and diffusion-mediated grating washout. These material variables feed back into the optical fields through the material-gain and polarization terms, while $N_{0j}$ also determines the linewidth-enhancement factor contribution to the optical phase, thereby closing the nonlinear carrier–field feedback. The complete equations and parameters are given in Supplementary Note 4.

Under single-element pumping, the optical spectra in Fig. 4a show two offset longitudinal-mode combs before the DPTR, associated with the in-phase and out-of-phase supermodes. Experimentally, each longitudinal mode at $(I_1, I_2) = (185,0)$ mA appears as an in-phase/out-of-phase doublet with a mean separation of 0.279 nm ($\Delta\beta = 2540\ \mathrm{m}^{-1}$), consistent with the real eigenvalue splitting in Fig. 1c. Within this region, the paired supermode components associated with each longitudinal mode broaden and merge into a local spectral envelope at $(P_1, P_2) = (5.449,0)$, matching the pronounced linewidth broadening measured at 188 mA. Beyond this region, narrow lines recover with the in-phase supermode selected in both the simulation at $(P_1, P_2) = (5.637,0)$ and the experiment at $I_1 = 210$ mA. The upper time-resolved TWM spectrum in Fig. 4c is calculated within the DPTR at $(P_1, P_2) = (5.449,0)$. The broadened longitudinal-mode bands remain visible throughout the 1 μs record, while their spectral intensities vary with time. The upper inset of Fig. 4c shows a pulse train with varying amplitudes and intervals, while the RF spectrum on the left of Fig. 4d retains a dominant peak, its harmonics and additional frequency components. This pulsed response agrees qualitatively with the measured evolution from periodic pulsation at 186 and 188 mA to irregular pulsed dynamics at 196 mA. The latter exhibits a non-repeating pulse train in Fig. 3a and additional discrete RF components in Fig. 4e.

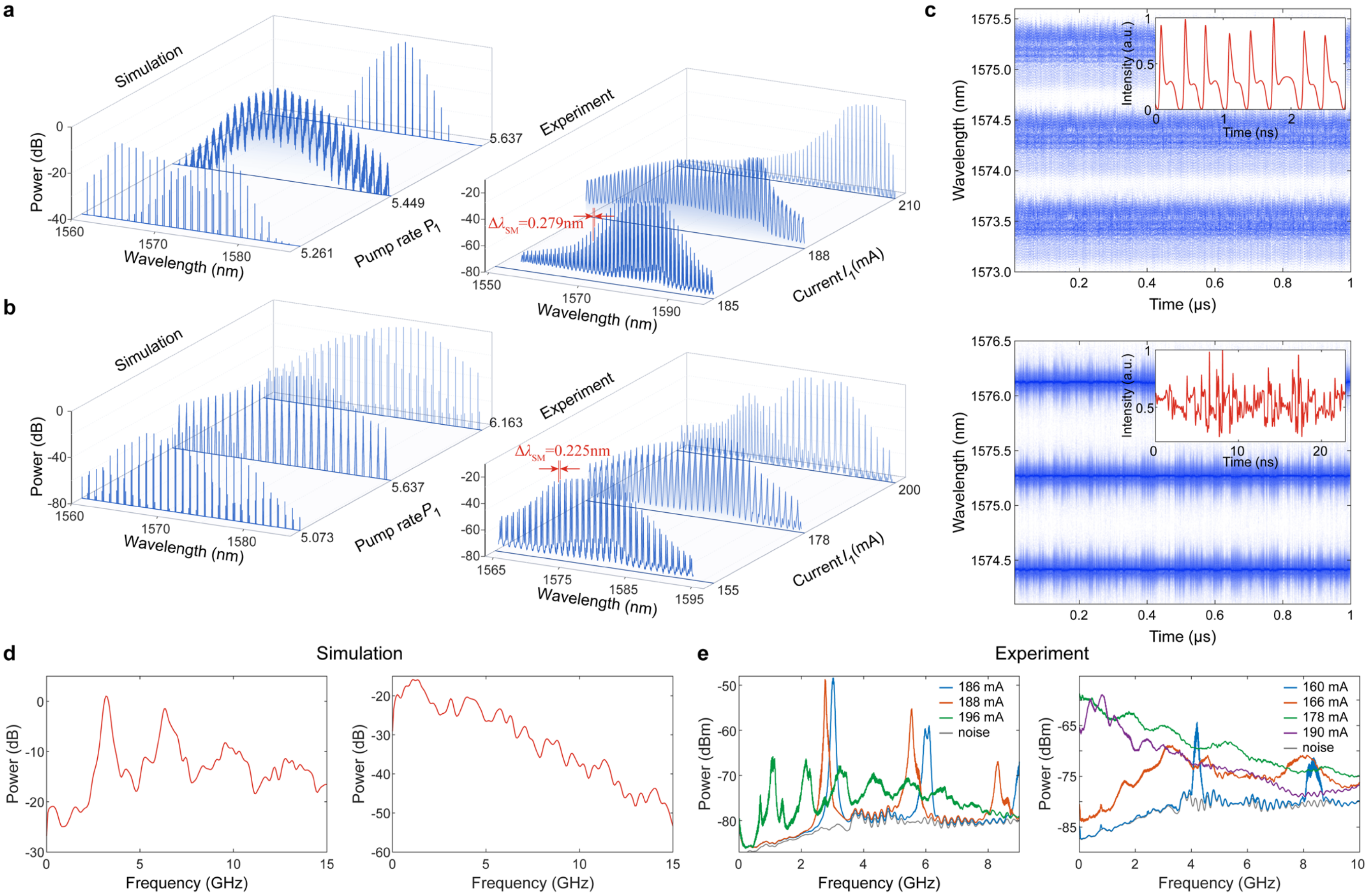

**Fig. 4 | Collective longitudinal-mode dynamics in simulation and experiment. a,b,** TWM simulated (left) and measured optical spectra (right) under single-element (a) and dual-element (b) pumping. In a, the simulations use $(P_1, P_2) = (5.261, 0)$, $(5.449, 0)$ and $(5.637, 0)$, and the measurements use $I_1 = 185$, 188 and 210 mA with $I_2 = 0$. In b, the simulations use $(P_1, P_2) = (5.073, 1.127)$, $(5.637, 1.127)$ and $(6.163, 1.127)$, and the measurements use $I_1 = 155$, 178 and 200 mA with $I_2 = 30$ mA. The values increase from front to back. $\Delta\lambda_{SM}$ denotes the average wavelength separation of the supermode doublet. **c,** Time-resolved optical spectra calculated from the TWM complex output field over 1 μs at $(P_1, P_2) = (5.449, 0)$ (top) and $(5.637, 1.127)$ (bottom). Insets show representative coherent-sum temporal outputs at the same pumping conditions. **d,** Simulated RF spectra at $(P_1, P_2) = (5.449, 0)$ (left) and $(5.637, 1.127)$ (right). **e,** Measured RF spectra at $I_1 = 186$, 188 and 196 mA with $I_2 = 0$ (left), and at $I_1 = 160$, 166, 178 and 190 mA with $I_2 = 30$ mA (right).

Under dual-element pumping, the optical spectra in Fig. 4b also show two offset supermode combs before the DPTR, at $(P_1, P_2) = (5.073,1.127)$ in the TWM and $(I_1, I_2) = (155,30)$ mA experimentally. Within this region, spectral broadening occurs around multiple longitudinal resonances at $(P_1, P_2) = (5.637,1.127)$, consistent with the broadened lines measured at 178 mA. Unlike single-element pumping, two resolved spectral groups re-emerge beyond the DPTR, at $(P_1, P_2) = (6.163,1.127)$ in the TWM and 200 mA experimentally. The lower time-resolved

TWM spectrum in Fig. 4c reveals persistent narrow peaks surrounded by fluctuating spectral wings over the 1 μs record. The lower inset of Fig. 4c shows irregular intensity fluctuations, accompanied by a broadband RF spectrum that decays towards higher frequencies on the right of Fig. 4d. Experimentally, Fig. 4e shows a discrete 4.2 GHz component and its harmonic at 160 mA, followed by broad RF spectra at 166, 178 and 190 mA. Together with the aperiodic outputs in Fig. 3a, this evolution agrees with the chaotic dynamics identified in Fig. 3. The few-gigahertz modulation frequency is comparable to the single-FP relaxation frequencies of 3.28 to 3.60 GHz measured in Supplementary Fig. S5, consistent with the relaxation-enhanced carrier and field response described by equations (6b,c).

The collective linewidth broadening in both pumping configurations reflects the coupling of the lasing modes to shared carrier reservoirs. The longitudinal modes are Fourier components of the same travelling-wave fields and, within each element, drive the same spatially resolved carrier fields $N_{0j}$ and $N_{\mathrm{g}j}$ through the total stimulated-depletion and counter-propagating-wave interference terms [51,52]. When the shared carrier variables become time dependent, their feedback through gain, polarization and carrier-induced phase modulates the amplitudes and phases of multiple lasing longitudinal modes. In this region, this shared material response distributes the nonlinear modulation across the comb, producing collective linewidth broadening around multiple longitudinal modes [29,47]. The reduced ODE captures the lateral carrier–field dynamics through the element fields $E_1$ and $E_2$, while the TWM resolves how the same carrier modulation is distributed over the Fabry–Perot longitudinal modes. Agreement between the TWM and experiment therefore shows that the carrier–field dynamics acts collectively across the multiple longitudinal mode comb.

## Discussion

The DPTR identifies a finite electrically accessible interval in which non-Hermitian optical mode reorganization is tied to changes among carrier–field attractors. The different bifurcation sequences and phase space organizations reached under single- and dual-element pumping show how the bias path controls the accessible dynamics. The attractor-associated effective Hamiltonian provides a spectral representation of these self-consistent states, while the full nonlinear dynamics determines their temporal evolution and stability. This joint description complements studies of above-threshold EPs and dynamic gain instabilities [23,25], while treating the DPTR as a dynamical operating region rather than a broadened EP degeneracy. The calculated persistence of this region at zero linewidth-enhancement factor further shows that carrier-induced index modulation is not required, because the carrier response can still feed back to the optical fields through differential gain.

Beyond controlling nonlinear dynamical states, the two injection currents also provide access to distinct temporal correlations of the emitted light, providing an additional degree of freedom for reconfigurable stochastic computing. To illustrate this possibility, we numerically evaluate a common fixed-delay AND operation using electrically selected periodic and chaotic states to achieve minimum selection and stochastic multiplication, respectively (Supplementary Note 5 and Supplementary Fig. S7) [53]. The arithmetic operation is thus reconfigured through electrical selection of the laser dynamics without changing the underlying processing scheme. Electrical programmability thus extends non-Hermitian laser engineering from stationary mode selection to electrical programming of nonlinear states and their functional correlations.

More broadly, the connection between non-Hermitian mode evolution and nonlinear attractors could be explored across other dynamical regimes of coupled photonic systems, including symmetry-broken bistability in nanolasers [57] and coupling-enabled soliton dynamics in Kerr microresonators [58,59]. Relating their optical mode spectra to the corresponding attractors could clarify how mode hybridization and nonlinear feedback jointly govern state coexistence, switching and coherent waveform formation. Such extensions could establish the broader applicability of attractor-associated spectral descriptions and open new opportunities for optical memory and coherent waveform generation.

# Methods

## Device and optical measurements

The device comprises two laterally coupled, independently biased laser elements. The 3-μm-wide ridges, separated by a 1.8-μm edge-to-edge gap, were defined by photolithography and inductively coupled plasma etching; the resulting Fabry–Perot cavity was 400 μm long. The top contact metal was subsequently patterned by photolithography and wet etching to form two electrically isolated injection electrodes, enabling independent control of $I_1$ and $I_2$. Near-field output was relayed onto an InGaAs camera using a 100× infinity-corrected microscope objective and tube lens; far-field angular profiles were measured beyond the Fraunhofer distance. Optical spectra were measured with a Yokogawa AQ6370D optical spectrum analyser using the 0.02 nm wavelength-resolution setting. The optical output for temporal and RF measurements was detected by a Finisar XPDV3120R photodetector (70 GHz nominal bandwidth). Temporal traces were acquired with a Tektronix DSA71254C oscilloscope (12.5 GHz analogue bandwidth; up to 100 GS $s^{-1}$ real-time sampling), and RF spectra were measured with a Keysight N9040B UXA signal analyser. Independent wavelength-shift, thermal-crosstalk and linewidth-enhancement factor measurements constrain the detuning and phase-feedback terms (see Supplementary Note 1).

## Nonlinear time-series analysis

For each experimental or model-generated scalar intensity record, delay coordinates were constructed within the Grassberger–Procaccia framework [29,46,48,49]. Let $x_n = x(n\Delta t)$, $n = 1, \ldots, N$, denote an intensity record sampled at interval $\Delta t$. For integer lag $l$ and embedding dimension $m$, the physical embedding delay $\tau$ and reconstructed state vector $x_n^{(m)}$ are

$$x_n^{(m)} = \left(x_n, x_{n+\ell}, \ldots, x_{n+(m-1)\ell}\right) \in (\mathbb{R}^m, \|\cdot\|_\infty), \tau = \ell\Delta t$$

Here $N_m = N - (m-1)l$ is the number of complete delay vectors and $\mathbb{R}^m$ is the real reconstruction space. Distances were evaluated with the maximum norm $\| u \|_\infty = \max_{1 \le k \le m} |u_k|$, where $u = (u_1, \ldots, u_m)$ and $u_k$ is its $k$-th component. After pairs within the Theiler window $W$ were excluded, the correlation sum $C_m(r)$ was evaluated as

$$C_m(r) = \frac{1}{M_{m,W}} \sum_{\substack{1 \le i < j \le N_m \\ |i-j| > W}} \Theta\left(r - \|x_{\mathrm{i}}^{(m)} - x_j^{(m)}\|_\infty\right)$$

Here $\mathrm{i}$ and $j$ index the $N_m$ delay vectors; $r > 0$ is the distance threshold; $W$ is the Theiler window in samples; $M_{m,W}$ is the number of admissible pairs; and $\Theta(q)$ is the Heaviside indicator, equal to one for $q \ge 0$ and zero otherwise. Thus, $C_m(r)$ estimates the invariant-measure-weighted probability that two delay vectors lie within distance $r$ of one another. For a deterministic invariant measure, the joint small-scale and large-embedding asymptotic relation is

$$C_m(r) \sim r^D \mathrm{e}^{-m\tau K_2}$$

The correlation dimension $D$ and $K_2$-entropy (second-order correlation entropy) then follow from the corresponding limits

$$D = \lim_{m \to \infty} \lim_{r \to 0} \frac{\partial \ln C_m(r)}{\partial \ln r}$$

$$K_2 = \lim_{m \to \infty} \lim_{r \to 0} \frac{1}{\tau} \ln \left[ \frac{C_m(r)}{C_{m+1}(r)} \right]$$

We denote the order-two correlation dimension by $D$ throughout this work. Because all norms on a finite-dimensional vector space are equivalent, the norm does not change the limiting exponent, although it can shift the finite-record scaling window.

The finite-resolution estimates of the correlation dimension $D$ and $K_2$-entropy were computed using correlation-sum estimators [50]. Convergence is assessed from a common scaling interval, saturation of $D$ with increasing embedding dimension and a plateau of $K_2$-entropy over the same interval. The representative experimental and simulated traces under dual-element pumping show these features and a finite positive $K_2$-entropy. Supplementary Note 3 gives additional convergence tests.

## Data availability

The data supporting the findings of this study are available from the corresponding author upon reasonable request.

## Code availability

The code supporting this study is available from the corresponding author upon reasonable request.

## Acknowledgements

This work was supported by the National Natural Science Foundation of China (62622520, 62605403), the Strategic Priority Research Program of CAS (Grant No. XDB1760201).

## Competing interests

The authors declare no competing interests.

# Supplementary Information for “Electrically switchable periodic-chaotic attractor in semiconductor lasers”

## Supplementary Note 1. Device output characteristics and calibration of model parameters

Independent measurements characterize the optical output and determine the current-induced cavity-mode detuning, the displacement of the material gain spectrum, thermal crosstalk and the linewidth enhancement factor used in the ODE and TWM.

### Current-induced wavelength shift

The wavelengths of individual Fabry–Perot longitudinal modes were followed as the drive current was varied. This shift measures the current-induced change in round-trip phase, while the displacement of the material gain spectrum is determined separately. A representative mode is fitted by

$$\lambda_m(I) = \lambda_{m0} + B_m I + A_m I^2. \tag{S1}$$

Here $\lambda_{m0}$ is the zero-current wavelength of longitudinal mode $m$, and $A_m$ and $B_m$ are the quadratic and linear fit coefficients, respectively. Across the tracked modes, $A_m \approx 5.6 \times 10^{-5}\ \mathrm{nm \cdot mA^{-2}}$ and $B_m \approx 0.0052\ \mathrm{nm \cdot mA^{-1}}$. The peak estimate of the material gain spectrum redshifts by 0.12 $\mathrm{nm \cdot mA^{-1}}$. The TWM uses the cavity-mode shift and the displacement of the material gain spectrum in separate detuning terms.

The longitudinal resonance condition and its first-order perturbation are

$$m\lambda_m = 2n_{\mathrm{eff}}L, \qquad \frac{\Delta\lambda_m}{\lambda_{m0}} = \frac{\Delta n_{\mathrm{eff}}}{n_{\mathrm{eff},0}} + \frac{\Delta L}{L}. \tag{S2}$$

Here $L$ is the cavity length and $n_{\mathrm{eff}}$ is the effective refractive index. Its current dependence may be written as $\Delta n_{\mathrm{eff}} = (\partial n_{\mathrm{eff}}/\partial N)\Delta N + (\partial n_{\mathrm{eff}}/\partial T)\Delta T$, including carrier-induced and thermo-optic contributions. The measured longitudinal-mode shift directly fixes the net cavity-resonance change. Using $\omega = 2\pi c/\lambda$, where $c$ is the speed of light, and the small-shift approximation gives

$$\delta\omega_j \simeq -\frac{2\pi c}{\lambda_{m0}^2}\Delta\lambda_m(I_j) = A_f I_j^2 + B_f I_j, \qquad j = 1,2. \tag{S3}$$

Accordingly, $\delta\omega_1 = A_f I_1^2 + B_f I_1$ and $\delta\omega_2 = A_f I_2^2 + B_f I_2$. The measured wavelength shift gives $A_f^{(0)} = -2\pi c A_m/\lambda_{m0}^2$ and $B_f^{(0)} = -2\pi c B_m/\lambda_{m0}^2$. Applying the thermal-crosstalk factor $\eta_{\mathrm{th}}$ defined below gives $A_f = \eta_{\mathrm{th}} A_f^{(0)}$ and $B_f = \eta_{\mathrm{th}} B_f^{(0)}$. A wavelength redshift therefore gives a negative angular-frequency detuning. The current-induced frequency detunings are used in both the reduced Hamiltonian and the TWM field equations; the measured displacement of the material gain spectrum determines the detuning of the gain peak. Fig. S1a,b summarizes the measured spectral shift and the quadratic fit used for the detuning calibration.

## Thermal crosstalk

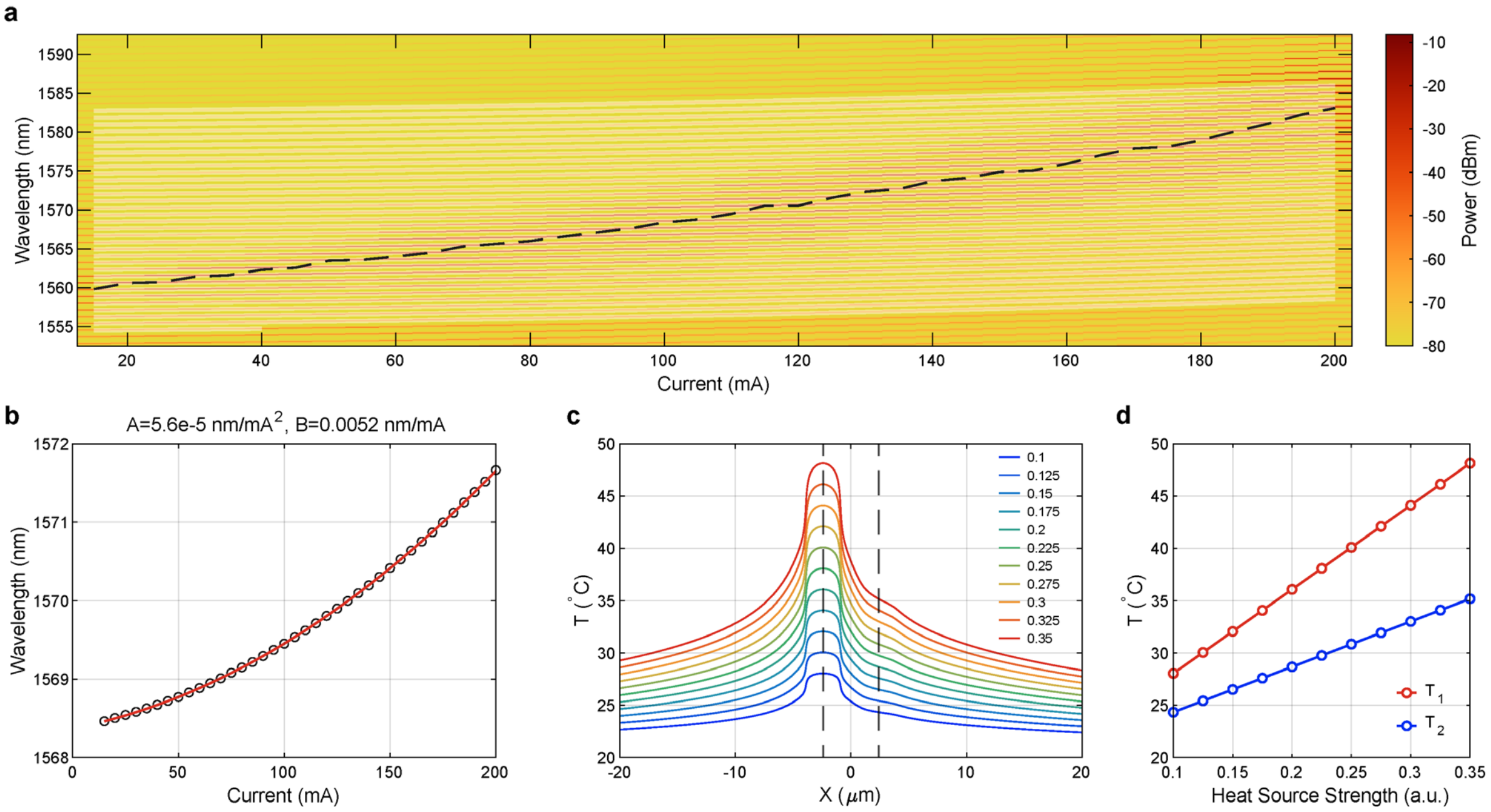

**Fig. S1 | Current-induced cavity-mode shift and thermal crosstalk. a,** Measured Fabry–Perot spectra versus drive current; the dashed curve follows the maximum of the material gain spectrum. **b,** Wavelength of a representative longitudinal mode with the quadratic fit in equation (S1). **c,** Simulated lateral temperature profiles for increasing heat source strength; dashed vertical lines mark the centres of the pumped and adjacent ridges. **d,** Temperatures evaluated at the centres of the pumped and adjacent ridges versus heat source strength.

A steady-state heat diffusion simulation was performed for the measured 1.8-$\mu$m lateral ridge separation. As the normalized heat source strength increases, the temperatures at the pumped and adjacent ridge centres rise approximately linearly. With $T_{\text{pump}}$, $T_{\text{adj}}$ and $T_0$ denoting the pumped-ridge, adjacent-ridge and reference temperatures, respectively, we define the thermal-crosstalk correction factor $\eta_{\text{th}} = (T_{\text{pump}} - T_{\text{adj}})/(T_{\text{pump}} - T_0)$. The factor remains approximately 0.54 over the simulated range and scales the current-induced cavity-mode detuning coefficients used in the ODE and TWM, $A_f = \eta_{\text{th}} A_f^{(0)}$ and $B_f = \eta_{\text{th}} B_f^{(0)}$. The simulated temperature profiles and ridge-centre temperatures are shown in Fig. S1c,d.

# Linewidth enhancement factor measurement

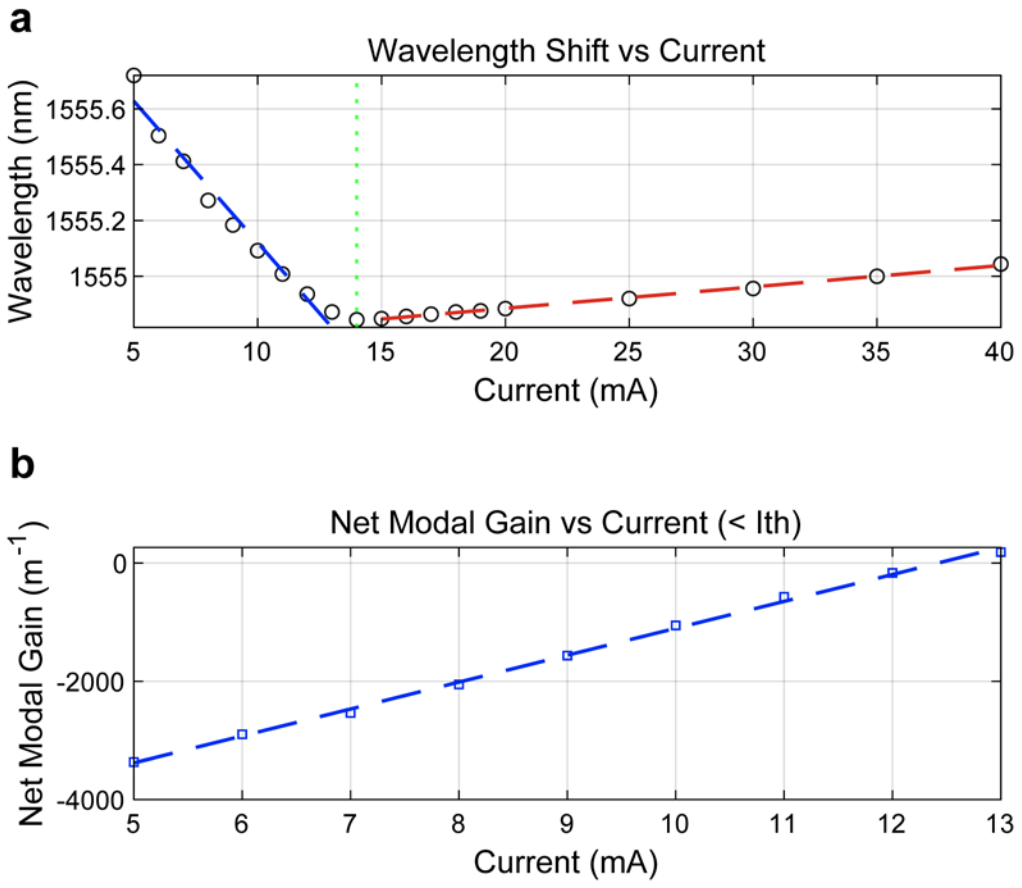

**Fig. S2 | Measurement of the linewidth enhancement factor. a,** Longitudinal-mode wavelength versus current below and above threshold; dashed fits separate the carrier-induced and thermal contributions, and the vertical line marks threshold. **b,** Net modal gain below threshold and its linear fit. The measured slopes give $\alpha = 3.98$; the ODE and TWM use $\alpha = 4$.

The linewidth enhancement factor quantifies carrier-induced amplitude–phase coupling [1] and is determined here from subthreshold amplified spontaneous emission (ASE) spectra. The net modal gain is extracted from the peak-to-valley modulation of the Fabry–Perot resonances using the method introduced by Hakki and Paoli [2]. For each selected mode, $P_{\text{max}}$ is the ASE peak power and $P_{\text{min}}$ is the arithmetic mean of the two adjacent minima. We define

$$\rho(I, \lambda_m) = \frac{P_{\text{max}}}{P_{\text{min}}}, x = \frac{\sqrt{\rho}-1}{\sqrt{\rho}+1}. \tag{S4}$$

Here $\rho$ is the peak-to-valley power ratio and $x$ is the Hakki–Paoli modulation factor. For $L = 400$ μm and facet power reflectivities $R_{\text{L}} = 0.99$ and $R_{\text{R}} = 0.70$, the net modal gain is

$$g_{\text{net}}(I, \lambda_m) = \frac{1}{L} \ln \left( \frac{x}{\sqrt{R_{\text{L}} R_{\text{R}}}} \right). \tag{S5}$$

The wavelength shift of the same longitudinal mode is used to extract the carrier-induced change in refractive index. Below threshold, its current dependence contains both carrier and thermal contributions. Above threshold, the carrier density and modal gain are clamped, leaving the thermal contribution as the dominant residual shift. The carrier contribution is therefore

$$\left( \frac{\mathrm{d}\lambda_m}{dI} \right)_N = \left( \frac{\mathrm{d}\lambda_m}{dI} \right)_{I<\text{th}} - \left( \frac{\mathrm{d}\lambda_m}{dI} \right)_{I>\text{th}}. \tag{S6}$$

Because the wavelength and net modal gain derivatives are taken with respect to the same current, the unknown factor $\mathrm{d}N/\mathrm{d}I$ cancels in the ratio. The group-index form of the longitudinal resonance condition gives

$$\alpha = -\frac{4\pi n_{\mathrm{g}}}{\lambda_m^2}\frac{\left(\frac{\mathrm{d}\lambda_m}{dI}\right)_N}{\frac{\mathrm{d}g_{\mathrm{net}}}{dI}}. \tag{S7}$$

For the selected mode, the wavelength slopes below and above threshold are $-0.1014$ and $+0.00768$ $\mathrm{nm \cdot mA^{-1}}$, giving a carrier contribution of $-0.10908$ $\mathrm{nm \cdot mA^{-1}}$. With $\mathrm{d}g_{\mathrm{net}}/\mathrm{d}I = 455.67$ $\mathrm{m^{-1} \cdot mA^{-1}}$, equation (S7) gives $\alpha = 3.98$; the ODE and TWM use $\alpha = 4$. Modes near the maximum of the material gain spectrum were excluded because spatial hole burning can weaken gain clamping there. In the dynamical models, the linewidth enhancement factor couples carrier-induced gain changes to phase and frequency. The wavelength-shift and net modal gain fits used in this extraction are shown in Fig. S2a,b.

## Light-current-voltage characteristics

The optical output power was measured using an integrating sphere during continuous-wave current sweeps. Figure S3 shows the light-current-voltage characteristics at fixed $I_2 = 0$ and 30 mA. Under dual-element pumping, the direct optical output exceeds 35 mW without external-cavity feedback.

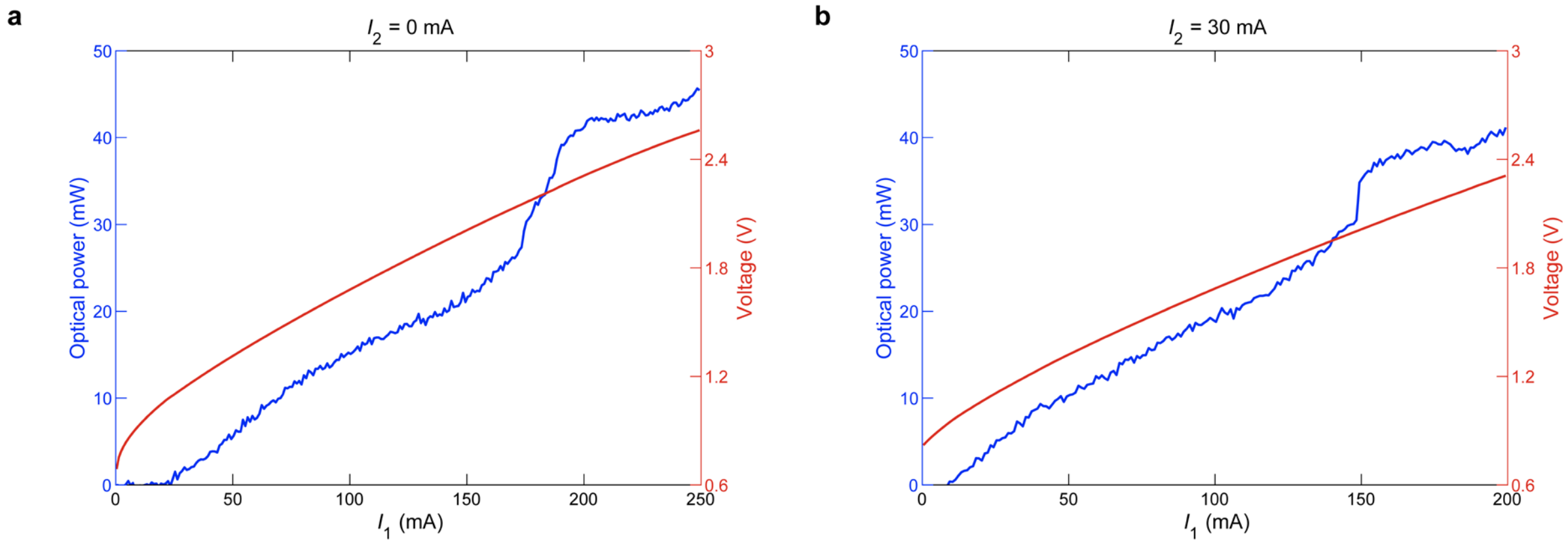

**Fig. S3 | Light-current-voltage characteristics. a,** $I_2 = 0$ mA. **b,** $I_2 = 30$ mA. Blue and red solid curves show the measured optical power (left axes) and voltage (right axes), respectively, versus $I_1$.

# Supplementary Note 2. Carrier-mediated self-energy, internal field drive and relaxation response

## Instantaneous and attractor-associated Hamiltonians

The instantaneous Hamiltonian $\mathbf{H}(t)$ and the propagation eigenvalues $\beta_{\pm}(t)$ of $\boldsymbol{H}(t)/v_{\mathrm{g}}$ are defined by equations (4) and (5) of the main text. For Fig. 1b, Fig. 1c and Fig. S4, the attractor-associated Hamiltonian $\mathbf{H}_{\mathrm{A}}$ is obtained by averaging the carrier-dependent diagonal entries over the late-time trajectory, and is then diagonalized. The plotted attractor-associated branches are therefore $\mathrm{eig}(\boldsymbol{H}_{\mathrm{A}}/v_{\mathrm{g}})$, not the time average of $\mathrm{eig}[\boldsymbol{H}(\mathrm{t})/v_{\mathrm{g}}]$. The coloured distributions in Fig. 1c record the time-weighted occupancy of the instantaneous eigenvalues $\beta_{\pm}(t)$. Because $\beta_{\pm}$ are optical eigenvalues with units of inverse length, this construction provides a spectral representation of the attractor but does not determine its temporal stability.

## Eigenvalue surfaces at zero linewidth enhancement factor

Setting $\alpha = 0$ removes the carrier-induced index term from equations (3) and (4) of the main text. The diagonal frequency term becomes $\gamma_j = \delta\omega_j/v_{\mathrm{g}}$, but the gain $G_j$ still depends on $N_j(\mathrm{t})$. Lateral coupling continues to modulate the photon density and stimulated carrier depletion, so the gain feedback remains present. Figure S4 shows eigenvalue surfaces without linewidth enhancement factor. The propagation eigenvalues are calculated from the averaged Hamiltonian as defined above.

The EP at zero detuning remains a localized eigenvalue coalescence, whereas the highlighted DPTR extends over a finite current interval at nonzero detuning. Unlike a prescribed stationary optical Hamiltonian model, the gain here is determined by the evolving carrier and optical fields. The finite DPTR at $\alpha = 0$ therefore shows that carrier-induced index modulation is not necessary for this regime. The carrier response can return to the fields through differential gain, as also follows from equation (S29).

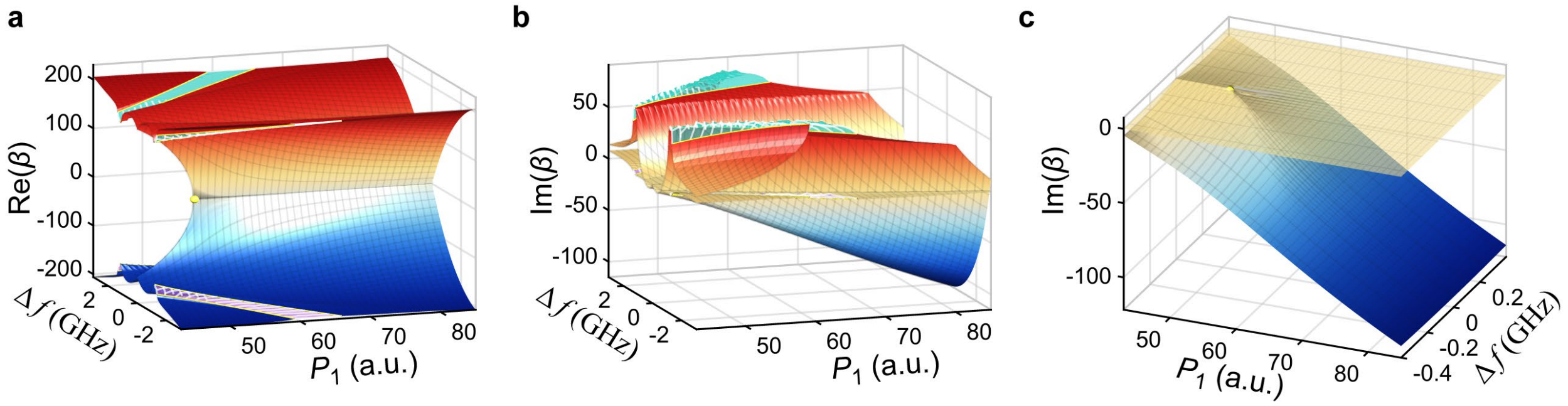

**Fig. S4 | Eigenvalue surfaces without linewidth enhancement factor. a,** Real and **b,** imaginary parts of the eigenvalues of the averaged Hamiltonian for $\alpha = 0$. **c,** Enlarged view of the imaginary eigenvalue surfaces near zero detuning. Cyan and violet regions identify the two eigenvalue sheets over the DPTR, with yellow curves marking their boundaries. Yellow markers indicate the zero-detuning EP.

## Carrier-mediated linear response

The spectral construction above summarizes the optical state. The characteristic frequencies and growth or decay rates of the coupled carrier–field response require linearization of both the complex fields and the carrier reservoirs. Eliminating the carrier perturbations by a Schur complement gives the carrier-mediated self-energy; opening one lateral-coupling branch gives the corresponding local response to the internal field drive. Both are derived from the autonomous equations (1)–(3) of the main text.

Consider a stationary operating point $\mathbf{X}_0$. The steady carrier densities and complex fields at this point are $N_{j0}$ and $E_{j0}$, respectively. The time-domain carrier and complex-field perturbations are written as

$$\boldsymbol{X}_0 = (N_{10}, E_{10}, N_{20}, E_{20})^{\mathrm{T}}, \qquad N_j = N_{j0} + n_j, \qquad E_j = E_{j0} + e_j. \tag{S8}$$

and collect $u = (e_1, e_1^*, e_2, e_2^*)^{\mathrm{T}}$ and $n = (n_1, n_2)^{\mathrm{T}}$. These vectors contain the time-domain perturbations. Direct differentiation of equations (1)–(3) of the main text gives

$$\dot{\boldsymbol{u}} = \boldsymbol{A}_E \boldsymbol{u} + \boldsymbol{B}_N \boldsymbol{n}, \qquad \dot{\boldsymbol{n}} = \boldsymbol{B}_E \boldsymbol{u} + \boldsymbol{A}_N \boldsymbol{n}. \tag{S9}$$

The complex-field Jacobian block with the carrier perturbations held fixed is

$$\boldsymbol{A}_E = \begin{pmatrix} H_1 & 0 & \mathrm{i}\kappa v_{\mathrm{g}} & 0 \\ 0 & H_1^* & 0 & -\mathrm{i}\kappa v_{\mathrm{g}} \\ \mathrm{i}\kappa v_{\mathrm{g}} & 0 & H_2 & 0 \\ 0 & -\mathrm{i}\kappa v_{\mathrm{g}} & 0 & H_2^* \end{pmatrix}. \tag{S10}$$

the coupling block from the carrier perturbations to the fields is

$$\boldsymbol{B}_N = \begin{pmatrix} \eta_1 & 0 \\ \eta_1^* & 0 \\ 0 & \eta_2 \\ 0 & \eta_2^* \end{pmatrix}. \tag{S11}$$

the carrier Jacobian block is

$$\boldsymbol{A}_N = \begin{pmatrix} -\gamma_{\mathrm{N},1} & 0 \\ 0 & -\gamma_{\mathrm{N},2} \end{pmatrix}. \tag{S12}$$

and the coupling block from the fields to the carrier perturbations is

$$\boldsymbol{B}_E = \begin{pmatrix} -\beta_1^* & -\beta_1 & 0 & 0 \\ 0 & 0 & -\beta_2^* & -\beta_2 \end{pmatrix}. \tag{S13}$$

The entries in these matrices are fixed by the ODE derivatives:

$$\begin{gathered} H_j = \frac{1-\mathrm{i}\alpha}{2}\Gamma v_{\mathrm{g}} g_j - \frac{1}{2\tau_{\mathrm{ph}}} - \mathrm{i}\delta\omega_j, \\ \gamma_{\mathrm{N},j} = R'(N_{j0}) + v_{\mathrm{g}}\chi a_j |E_{j0}|^2, \qquad \beta_j = v_{\mathrm{g}}\chi g_j E_{j0}, \\ \eta_j = \frac{1-\mathrm{i}\alpha}{2}\Gamma v_{\mathrm{g}} a_j E_{j0}. \end{gathered} \tag{S14}$$

Here $g_j = g(N_{j0})$, $a_j = (\partial g/\partial N)|N_{j0} = g_0/N_{j0}$, and $R'(N_{j0}) = A + 2BN_{j0} + 3CN_{j0}^2$. For compactness, $\tau_{\mathrm{ph}} = [v_{\mathrm{g}}(\alpha_{\mathrm{i}} + \alpha_{\mathrm{m}})]^{-1}$. For the same stationary operating point, each normal mode of the linearized system is taken to have the common time dependence $\mathrm{e}^{st}$. In equations (S15)–(S17), $\boldsymbol{u}$ and $\boldsymbol{n}$ are the corresponding field- and carrier-perturbation amplitudes, and $s$ is the complex growth rate; a general small perturbation is a superposition of these modes. The carrier-perturbation amplitude is then

$$\boldsymbol{n} = (s\mathbf{I}_2 - \boldsymbol{A}_N)^{-1}\boldsymbol{B}_E\boldsymbol{u}. \tag{S15}$$

Substitution into the field equation defines the frequency-dependent carrier self-energy

$$\boldsymbol{\Sigma}_N(s) = \boldsymbol{B}_N(s\mathbf{I}_2 - \boldsymbol{A}_N)^{-1}\boldsymbol{B}_E. \tag{S16}$$

and gives the characteristic equation of the coupled carrier–field response

$$\det[s\mathbf{I}_4 - \boldsymbol{A}_E - \boldsymbol{\Sigma}_N(s)] = 0. \tag{S17}$$

Equation (S16) is the exact Schur complement of the stationary linearized ODE. It represents the sequence in which a field fluctuation changes stimulated carrier depletion and the carrier perturbation feeds back through differential gain and carrier-induced phase modulation. Equation (S17) is the characteristic equation of the linearized carrier–field system. Its roots determine the growth or decay rates and oscillation frequencies of small perturbations around the stationary operating point.

## Internal field drive and photon density forcing

To expose the frequency-selection mechanism, treat the lateral coupling term from element $k$ as an internal field drive acting on element $j$:

$$f_{\mathrm{E},j} = \mathrm{i}\kappa v_{\mathrm{g}} E_k, \qquad j \neq k. \tag{S18}$$

The quantity $f_{\mathrm{E},j}$ is the contribution of lateral coupling to the complex field rate. To determine how this term perturbs the local carrier–photon subsystem, we evaluate its contribution to the photon density rate using the same field normalization as in the ODE:

$$S_j = \chi \left|E_j\right|^2. \tag{S19}$$

The corresponding contribution to the photon density equation is

$$f_{\mathrm{P},j} = \chi \left( E_j^* f_{\mathrm{E},j} + E_j f_{\mathrm{E},j}^* \right) = 2\chi \, \mathrm{Re} \left[ E_j^* f_{\mathrm{E},j} \right]. \tag{S20}$$

Writing $E_j = \sqrt{(S_j/\chi)} \, \mathrm{e}^{\mathrm{i}\varphi_j}$ and $\Delta\varphi = \varphi_2 - \varphi_1$, the coherent photon-transfer rates are equal and opposite:

$$\begin{gathered} f_{\mathrm{P},1} = -2\kappa v_{\mathrm{g}} \sqrt{S_1 S_2} \sin\Delta\varphi, \\ f_{\mathrm{P},2} = +2\kappa v_{\mathrm{g}} \sqrt{S_1 S_2} \sin\Delta\varphi = -f_{\mathrm{P},1}. \end{gathered} \tag{S21}$$

Because $f_{\mathrm{E},j}$ is generated by the field of the other element, it acts as an internal coupling drive. Retaining both coupling equations recovers the original autonomous system; no external optical field is introduced.

## Carrier–photon response near the relaxation oscillation

Following the carrier–photon small-signal analysis of Coldren et al. [3], consider the same local stationary state ($N_{j0}$, $S_{j0}$). Write $N_j(t) = N_{j0} + N_{1,j} \, \mathrm{e}^{\mathrm{i}\omega t}$, $S_j(t) = S_{j0} + S_{1,j} \, \mathrm{e}^{\mathrm{i}\omega t}$, and $f_{\mathrm{P},j}(t) = f_{\mathrm{P},j,0} + f_{\mathrm{P},j,\omega} \, \mathrm{e}^{\mathrm{i}\omega t}$. This local calculation prescribes a real angular frequency $\omega$ and evaluates the harmonic response at $s = \mathrm{i}\omega$, whereas $s$ in equations (S15)–(S17) is the generally complex eigenvalue parameter. $N_{1,j}$ and $S_{1,j}$ are therefore first-order complex perturbation amplitudes. In particular, $N_{1,j}$ is the frequency-domain amplitude of the same carrier perturbation $n_j$ introduced in equation (S8). After the common factor $\mathrm{e}^{\mathrm{i}\omega t}$ is divided out, linearizing the carrier and photon density equations gives

$$\begin{pmatrix} \gamma_{\mathrm{NN},j} + \mathrm{i}\omega & \gamma_{\mathrm{NP},j} \\ -\gamma_{\mathrm{PN},j} & \gamma_{\mathrm{PP},j} + \mathrm{i}\omega \end{pmatrix} \begin{pmatrix} N_{1,j} \\ S_{1,j} \end{pmatrix} = \begin{pmatrix} 0 \\ f_{\mathrm{P},j,\omega} \end{pmatrix}. \tag{S22}$$

where all four rate coefficients are evaluated at the same operating point and inherited from the ODE:

$$\begin{gathered} \gamma_{\mathrm{NN},j} = R'\left(N_{j0}\right) + v_{\mathrm{g}} a_j S_{j0}, \qquad \gamma_{\mathrm{NP},j} = v_{\mathrm{g}} g_j, \\ \gamma_{\mathrm{PN},j} = \Gamma v_{\mathrm{g}} a_j S_{j0}, \qquad \gamma_{\mathrm{PP},j} = \frac{1}{\tau_{\mathrm{ph}}} - \Gamma v_{\mathrm{g}} g_j. \end{gathered} \tag{S23}$$

The determinant of equation (S22) is

$$D_j(\omega) = \left(\gamma_{\mathrm{NN},j} + \mathrm{i}\omega\right)\left(\gamma_{\mathrm{PP},j} + \mathrm{i}\omega\right) + \gamma_{\mathrm{NP},j}\gamma_{\mathrm{PN},j} = \omega_{\mathrm{R},j}^2 - \omega^2 + \mathrm{i}\omega\gamma_{\mathrm{R},j}. \tag{S24}$$

with the relaxation oscillation frequency and damping rate

$$\omega_{\mathrm{R},j}^2 = \gamma_{\mathrm{NN},j}\gamma_{\mathrm{PP},j} + \gamma_{\mathrm{NP},j}\gamma_{\mathrm{PN},j}, \quad \gamma_{\mathrm{R},j} = \gamma_{\mathrm{NN},j} + \gamma_{\mathrm{PP},j}. \tag{S25}$$

Inverting equation (S22) gives the carrier and photon density responses

$$N_{1,j} = -\frac{\gamma_{\mathrm{NP},j}}{D_j(\omega)} f_{\mathrm{P},j,\omega}, \quad S_{1,j} = \frac{\gamma_{\mathrm{NN},j}+\mathrm{i}\omega}{D_j(\omega)} f_{\mathrm{P},j,\omega}. \tag{S26}$$

Equations (S24)–(S26) give the relaxation oscillation denominator and its complex roots directly from the reduced carrier–field model. When the modulation frequency generated by the coupling approaches $\omega_{\mathrm{R},j}$, the carrier and photon density responses are enhanced, strengthening the resulting gain and phase modulation of the optical field.

## Measurement of the relaxation oscillation frequency in a stand-alone Fabry–Perot laser

The relaxation oscillation response was measured independently in a stand-alone Fabry–Perot laser. RF power spectra were recorded at 160, 180 and 200 mA with a 1 MHz resolution bandwidth and a 50 Ω load. The amplifier-off and laser-off spectra were used to determine the instrument background and amplifier response; the laser-on spectra contain the broad carrier–photon resonance.

After conversion from dBm to linear electrical power, the source power spectral density and relative intensity noise are

$$S_{\mathrm{P}}(f) = \frac{P_{\mathrm{L}}(f)-P_{\mathrm{B}}(f)}{G_{\mathrm{amp}}(f)B_{\mathrm{R}}}, \; \mathrm{RIN}(f) = \frac{S_{\mathrm{P}}(f)-2qI_{\mathrm{ph}}R_{\mathrm{load}}}{R_{\mathrm{load}}{I_{\mathrm{ph}}}^2}. \tag{S27}$$

Here $S_{\mathrm{P}}(f)$ is the source electrical power spectral density and $\mathrm{RIN}(f)$ is the relative intensity noise. $P_{\mathrm{L}}$ and $P_{\mathrm{B}}$ are the laser-on and amplified laser-off electrical powers, $G_{\mathrm{amp}}(f)$ is the measured amplifier gain, $B_{\mathrm{R}}$ is the resolution bandwidth, $I_{\mathrm{ph}}$ is the DC photocurrent, $R_{\mathrm{load}}$ is the load resistance, and $q$ is the elementary charge. The broad resonance is fitted with the carrier-density noise response derived by Vahala and Yariv [4], which has the same second-order relaxation denominator as equations (S24)–(S26):

$$\mathrm{RIN}_{\mathrm{fit}}(f) = \frac{K_{\mathrm{R}}(b_{\mathrm{R}}+f^2)}{(f_{\mathrm{R}}^2-f^2)^2+\gamma_{\mathrm{R}}^2 f^2} + C_{\mathrm{R}}. \tag{S28}$$

$K_{\mathrm{R}}$ is the response scale, $b_{\mathrm{R}}$ sets the frequency-independent part of the numerator, and $C_{\mathrm{R}}$ is the residual background. The relaxation oscillation frequency $f_{\mathrm{R}}$ and damping rate $\gamma_{\mathrm{R}}$ are obtained from the complete resonance fit rather than from the highest measured spectral point. The fitted relaxation oscillation frequency increases from 3.28 to 3.60 GHz between 160 and 200 mA. This measurement establishes the intrinsic carrier–photon response of a single Fabry–Perot laser for comparison with the carrier–field modulation frequencies of the coupled device. The measured electrical spectra and corresponding RIN fits are shown in Fig. S5a,b.

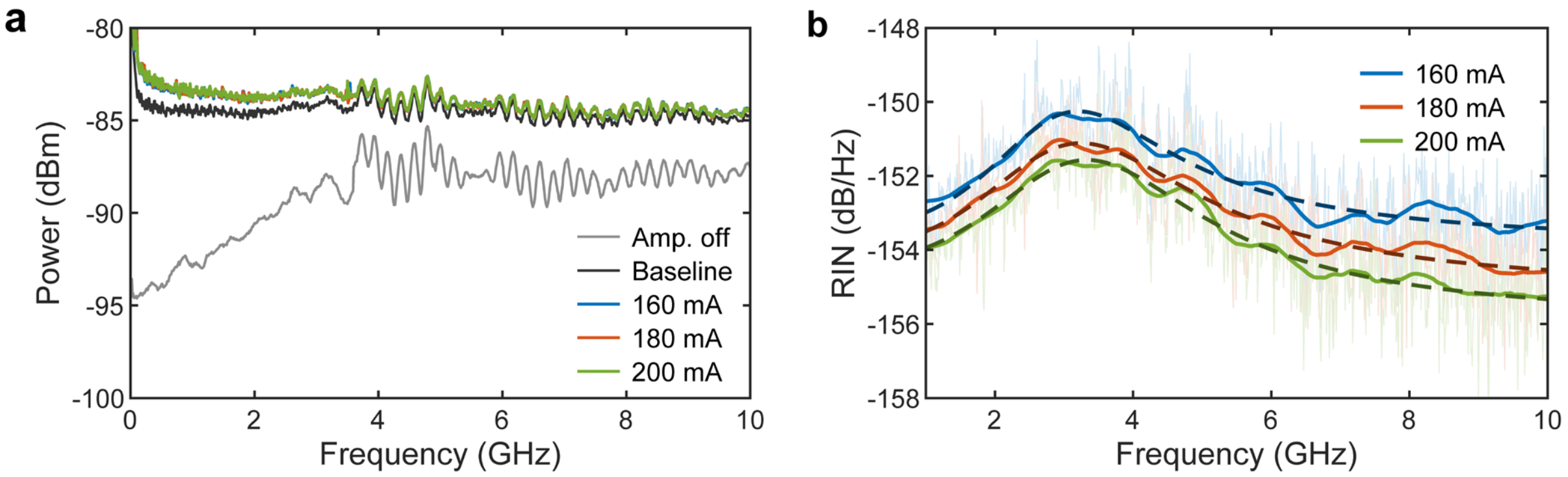

**Fig. S5 | Relaxation oscillation response of a stand-alone Fabry–Perot laser. a,** Electrical spectra for the amplifier-off state, laser-off background and lasing states at 160, 180 and 200 mA. **b,** Relative intensity noise spectra from equation (S27); dashed curves are fits to equation (S28). The fitted $f_{\mathrm{R}}$ values are 3.28, 3.44 and 3.60 GHz at 160, 180 and 200 mA, respectively.

## Carrier-mediated return and nonlinear dynamics in the DPTR

The enhanced carrier response modulates the gain and, through the linewidth enhancement factor, the optical frequency of element $j$:

$$\delta g_j = a_j N_{1,j}, \qquad \delta \nu_j = \frac{\alpha \Gamma v_{\mathrm{g}} a_j}{4\pi} N_{1,j}. \tag{S29}$$

Here $\delta g_j$ and $\delta \nu_j$ are the gain and optical-frequency perturbations. When $\alpha = 0$, the frequency modulation term vanishes but $\delta g_j$ remains finite. Differential gain therefore provides an amplitude return channel even when $\alpha = 0$, whereas nonzero $\alpha$ adds carrier-induced phase and frequency modulation. The zero-LEF surfaces in Fig. S4 show that a finite DPTR can persist through this gain feedback. The carrier-mediated response to the coupled field is

$$E_k \overset{\mathrm{i}\kappa v_\mathrm{g}}{\rightarrow} f_{\mathrm{E},j} \overset{2\chi\,\mathrm{Re}\left[E_j^*(\cdot)\right]}{\rightarrow} f_{\mathrm{P},j} \overset{D_j^{-1}(\omega)}{\rightarrow} \left(N_{1,j}, S_{1,j}\right) \overset{\delta g_j, \delta \nu_j}{\rightarrow} E_j. \tag{S30}$$

In the coupled system, this carrier response modifies the fields that drive both reservoirs, closing the feedback loop. Electrical bias simultaneously changes the coupling-induced photon-density modulation, the carrier operating points and the relaxation response of both elements. The DPTR is the finite pump interval in which the resulting carrier response feeds back strongly enough to reorganize the carrier–field attractor.

The small-signal analysis identifies the frequency-selective carrier response. Classification of the nonlinear attractors and identification of chaos require the full trajectories and the invariant analysis below.

## Supplementary Note 3. Nonlinear time-series analysis

The correlation dimension $D$ and $K_2$-entropy estimates introduced in Methods were computed using the TISEAN implementation [5]. The three-dimensional delay-coordinate portraits in Fig. 3a visualize the reconstructed dynamics; the invariant estimates use higher-dimensional embeddings. The criteria are

- a common scaling interval over which $\ln C_m(r)$ varies approximately linearly with $\ln r$ for successive embedding dimensions $m$, where $r$ is the correlation-sum distance scale;
- saturation of $D$ as $m$ increases;
- a finite non-negative $K_2$ plateau over the same scaling interval;
- stability against changes in embedding dimension and in the chosen scaling interval.

### Representative convergent estimates

The experimental trace at $(I_1, I_2) = (178, 30)$ mA gives $D = 2.75$ and $K_2 = 5.75$ GHz. The trace from the reduced ODE at $(P_1, P_2) = (4.325, 1.127)$, after applying the 12.5 GHz response of the oscilloscope, gives $D = 2.76$ and $K_2 = 5.28$ GHz. Supplementary Fig. S6 shows similar convergence tests at the other dual-element bias points. At fixed $I_2 = 30$ mA, the experimental pairs $(D, K_2)$, with $K_2$ reported in GHz, are (1.43, 0.36), (2.21, 3.14), (2.24, 4.86), (2.39, 3.21), (2.75, 5.75), (3.03, 3.96) and (2.58, 2.08) for $I_1 = 160$, 162, 166, 172, 178, 180 and 190 mA, respectively. For each reported estimate, the scaling interval is identified from the local-slope curves and the $K_2$ plateau is evaluated over the corresponding embedding range. The finite-record estimates differ from the ideal limits because the delay-reconstructed trajectory does not retrace an infinitely thin closed curve. At $I_1$=160 mA, the repeatable pulse train, the recurrent loop-like skeleton of the delay reconstruction and the dominant RF line near 4.2 GHz identify a periodic reference state. An ideal noise-free limit cycle has $D$=1 and $K_2$=0, because its attractor is a one-dimensional closed orbit with no exponential information production. The finite-record values $D$=1.43 and $K_2$=0.36 GHz therefore do not indicate deterministic chaos. Small cycle-to-cycle variations in pulse amplitude and timing, together with measurement noise and slow drift, spread the measured points around the underlying periodic orbit.

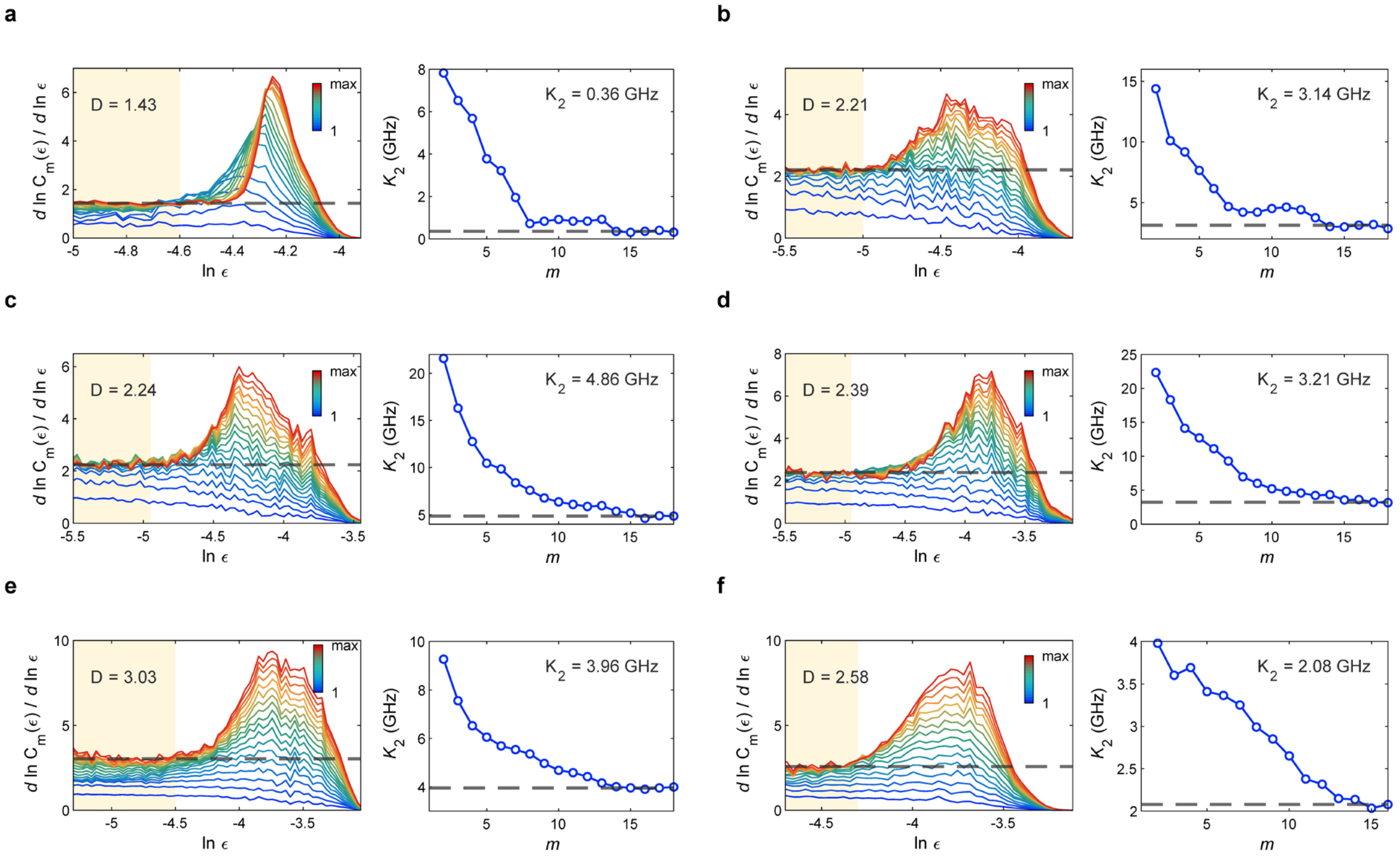

**Fig. S6 | Additional G-P analysis under dual-element pumping. a–f,** Results for $I_2$ = 30 mA and $I_1$ = 160, 162, 166, 172, 180 and 190 mA, respectively. Each panel shows the local correlation slopes and $K_2$ convergence with embedding dimension.

## Supplementary Note 4. Travelling-wave model and spectral analysis

The TWM resolves longitudinal propagation in each element through forward and backward fields, a finite bandwidth polarization response, the mean carrier density and the carrier grating associated with spatial hole burning. The Fabry–Perot longitudinal modes follow from propagation over $0 \leq z \leq L$ and the facet boundary conditions

$$F_j(0,t) = \sqrt{R_{\mathrm{L},j}} B_j(0,t), B_j(L,t) = \sqrt{R_{\mathrm{R},j}} F_j(L,t). \tag{S31}$$

With lateral coupling between copropagating fields, the forward and backward propagation equations are

$$\begin{aligned}
\left(\partial_z + v_{\mathrm{g}}^{-1} \partial_t\right) F_j &= -\frac{\alpha_{\mathrm{i}} F_j}{2} + \frac{\Gamma P_{fj}}{2} - \frac{\mathrm{i}\alpha\Gamma g_{\mathrm{LEF,f}j} F_j}{2} + \mathrm{i}\kappa F_k - \mathrm{i}\left(\frac{\delta\omega_j}{v_{\mathrm{g}}}\right) F_j, \\
\left(-\partial_z + v_{\mathrm{g}}^{-1} \partial_t\right) B_j &= -\frac{\alpha_{\mathrm{i}} B_j}{2} + \frac{\Gamma P_{\mathrm{b}j}}{2} - \frac{\mathrm{i}\alpha\Gamma g_{\mathrm{LEF,b}j} B_j}{2} + \mathrm{i}\kappa B_k - \mathrm{i}\left(\frac{\delta\omega_j}{v_{\mathrm{g}}}\right) B_j.
\end{aligned} \tag{S32}$$

The facet power reflectivities $R_{\mathrm{L},j}$ and $R_{\mathrm{R},j}$ set the left and right boundary conditions. The forward and backward fields are $F_j$ and $B_j$, their polarization responses are $P_{\mathrm{f},j}$ and $P_{\mathrm{b},j}$, and $k \neq j$ labels the other element. The current-induced cavity-mode detuning $\delta\omega_j$ is obtained from the measured longitudinal-mode shift in equation (S3) and is used in both the reduced ODE and the TWM. The gain-spectrum detuning $\Delta\omega_{\mathrm{g},j}$ enters the polarization response separately. The polarization variables describe the finite bandwidth of the material gain and obey

$$\begin{aligned}
\frac{\mathrm{d}P_{fj}}{\mathrm{d}t} &= \frac{Q_{fj} - P_{fj}}{\tau_{\mathrm{d}}} - \mathrm{i}\Delta\omega_{\mathrm{g}j} P_{fj}, \\
\frac{\mathrm{d}P_{\mathrm{b}j}}{\mathrm{d}t} &= \frac{Q_{\mathrm{b}j} - P_{\mathrm{b}j}}{\tau_{\mathrm{d}}} - \mathrm{i}\Delta\omega_{\mathrm{g}j} P_{\mathrm{b}j}.
\end{aligned} \tag{S33}$$

where $\tau_{\mathrm{d}}$ is the polarization dephasing time, set to $\hbar/(10 \text{ meV})$, and $\Delta\omega_{\mathrm{g},j}$ is the detuning of the material gain spectrum centre. The polarization source terms $Q_{\mathrm{f},j}$ and $Q_{\mathrm{b},j}$ include spatial hole burning:

$$Q_{fj} = g_{0j} F_j + g_{\mathrm{g}j} B_j, \qquad Q_{\mathrm{b}j} = g_{0j} B_j + g_{\mathrm{g}j}^{*} F_j. \tag{S34}$$

The explicit gain compression coefficient is set to zero. The average gain and first carrier grating contribution are

$$g_{0j} = g_0 \ln\left(\frac{N_{0j} + N_{\mathrm{s}}}{N_{\mathrm{tr}} + N_{\mathrm{s}}}\right), g_{gj} = \frac{g_0}{N_{0j} + N_{\mathrm{s}}} N_{gj}. \tag{S35}$$

Here $g_{0,j}$ is the local material gain and $g_{\mathrm{g},j}$ is the first carrier-grating gain contribution. The coefficient $g_0$ is the logarithmic gain coefficient, $N_{\mathrm{tr}}$ is the transparency density, $N_{\mathrm{s}}$ is the gain offset, $N_{0j}$ is the mean carrier density, and $N_{\mathrm{g},j}$ is the complex first-order carrier-grating amplitude. The longitudinally resolved mean carrier density obeys

$$\frac{\partial N_{0j}}{\partial t} = \frac{\eta_{\mathrm{i}} I_j}{qV} - R\left(N_{0j}\right) - v_{\mathrm{g}} \chi \operatorname{Re}\left(F_j^{*} P_{fj} + B_j^{*} P_{\mathrm{b}j}\right) + D_n \frac{\partial^2 N_{0j}}{\partial z^2}. \tag{S36}$$

Here $\eta_{\mathrm{i}}$ is the injection efficiency, $I_j$ is the drive current, $q$ is the elementary charge, $V$ is the active volume, and $D_{\mathrm{n}}$ is the carrier diffusion coefficient. The carrier grating $N_{\mathrm{g},j}$ obeys

$$\frac{\partial N_{\mathrm{g}j}}{\partial t} = -\left(A + 2BN_{0j} + 3CN_{0j}^2\right)N_{\mathrm{g}j} - v_{\mathrm{g}}\chi Q_{\mathrm{g}j} + D_n\left(\frac{\partial^2}{\partial z^2} - 4\beta_0^2\right)N_{\mathrm{g}j}. \tag{S37}$$

where $Q_{\mathrm{g},j}$ is the interference term that drives the carrier grating:

$$Q_{\mathrm{g}j} = \frac{B_j^* P_{fj} + F_j P_{\mathrm{b}j}^*}{2}. \tag{S38}$$

The linewidth enhancement factor contribution in equation (S32) uses the mean of the instantaneous carrier gain and the relaxed polarization gain:

$$g_{\mathrm{LEF},f,j} = \frac{1}{2}\left[g_{0j} + \mathrm{Re}\left(\frac{P_{f,j}}{F_j}\right)\right], \qquad g_{\mathrm{LEF},\mathrm{b},j} = \frac{1}{2}\left[g_{0j} + \mathrm{Re}\left(\frac{P_{\mathrm{b},j}}{B_j}\right)\right]. \tag{S39}$$

Here $g_{\mathrm{LEF},\mathrm{f},j}$ and $g_{\mathrm{LEF},\mathrm{b},j}$ are the effective carrier gains multiplying the linewidth enhancement factor in the forward and backward field equations. The current-induced material gain spectrum redshift is measured in Supplementary Note 1. Through equation (S33), $\Delta\omega_{\mathrm{g},j}$ shifts the polarization-mediated gain spectrum relative to the Fabry–Perot longitudinal modes. Equations (S31)–(S39) give the complete TWM corresponding to equation (7) of the main text. They include bidirectional propagation, facet selection of the longitudinal modes, finite gain bandwidth, stimulated carrier depletion, carrier diffusion and spatial hole burning. The measured longitudinal-mode shift determines $\delta\omega_j$ in both the ODE and TWM, whereas the measured material gain-spectrum redshift determines $\Delta\omega_{\mathrm{g},j}$; the model therefore preserves the measured relative motion of the gain spectrum and the Fabry–Perot modes.

## Supplementary Note 5. Reconfigurable stochastic computing

The schematic of the proposed stochastic computing scheme is shown in Supplementary Fig. S7a. In the proposed photonic architecture, the laser output is divided into two optical paths and encoded into binary streams $A(t)$ and $B(t)$, representing the input probabilities $p$ and $q$, respectively. A fixed temporal delay is introduced between the streams before a common AND operation, with the output probability $r$ determined by the fraction of coincident high states. Maximally positively correlated inputs yield $r = \min(p, q)$, whereas statistically independent inputs yield $r = pq$. Electrical control of the laser attractors thus provides a physical means of reconfiguring arithmetic functions without changing the computing architecture.

We evaluate this functionality for two experimentally accessed states in DPTR through numerical implementation of the encoding and logic operations. An empirical cumulative distribution and adaptive threshold calibration establish the input probabilities for each state. With a fixed delay of $\tau = 0.33$ ns, the periodic state at $(I_1, I_2) = (186, 0)$ mA approaches minimum selection (Supplementary Fig. S7b), whereas the chaotic state at (190, 30) mA approaches stochastic multiplication (Supplementary Fig. S7c). The orange dotted contours indicate the corresponding ideal relations, against which the probability maps yield root mean square errors of 0.0030 and 0.0011, respectively.

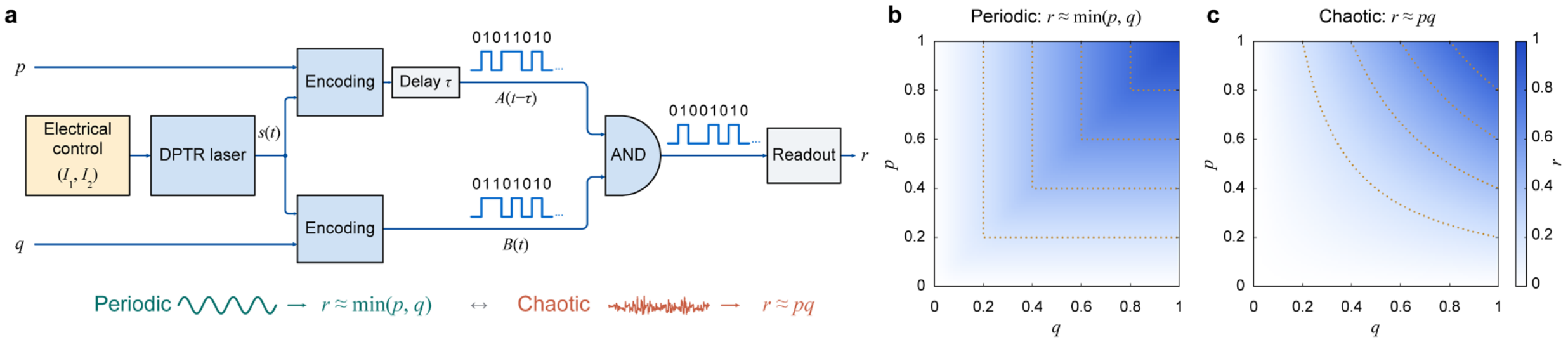

**Fig. S7 | Reconfigurable stochastic computing with an electrically programmable laser source a,** Schematic of the proposed stochastic computing scheme. Electrical control $(I_1, I_2)$ selects the laser dynamics, and the intensity $s(t)$ feeds encoders for $p$ and $q$. The readout obtains $r$ from $A(t - \tau)$ AND $B(t)$. **b,c,** Output probability maps for the periodic and chaotic states, respectively. Blue shading denotes $r$, while orange dotted contours mark ideal $\min(p, q)$ (b) and $pq$ (c) relations.

## Supplementary References